\documentclass[sigconf]{aamas}

\usepackage{balance} % for balancing columns on the final page

\usepackage{amsmath,amsthm}

\usepackage{amssymb}
\usepackage{booktabs}
\usepackage{array}
\usepackage{enumitem}
\usepackage{natbib}
\everymath{\displaystyle}
\newtheorem{proposition}{Proposition}
\newtheorem{theorem}{Theorem}
\newtheorem{lemma}{Lemma}
\newtheorem{corollary}{Corollary}
\newtheorem{definition}{Definition}
\newtheorem{remark}{Remark}

\title[When a Policy Objective Gets Lost in Translation]{When a Policy Objective Gets Lost in Translation: Formalizing and Realigning a Deployed Land-Allocation Platform}

\author{Garima Shakya}
\affiliation{
  \institution{IIT Palakkad}
  \city{Palakkad}
  \country{India}}
\email{garima@iitpkd.ac.in}

\author{Sk Imteyaj Ali Azad}
\affiliation{
  \institution{IIT Palakkad}
  \city{Palakkad}
  \country{India}}
\email{skimteyajaliazad@gmail.com}

\author{Lakshay Verma}
\affiliation{
  \institution{Ahmedabad University}
  \city{Ahmedabad}
  \country{India}}
\email{lakshay.v@ahduni.edu.in}

\begin{abstract}
Policy objectives are written in prose; algorithms optimize functions. The translation between them can fail silently: a mechanism runs correctly and faithfully optimizes its score while missing the objective it was built to serve. We give an instrument for diagnosing such failures: a ladder of nested relaxations whose consecutive differences are nonnegative, telescope to the entire shortfall, and charge each part to a single design decision. We instantiate it on NAWO-DHAN, Kerala's deployed platform, for allocating roughly 1.03~lakh hectares of fallow land to farmer groups through a scoring auction whose score is only a proxy for the stated objective, land brought under cultivation. The shortfall resolves into four terms: a plot-size floor, an eligibility gate, demand never expressed because applying is costly, and matches lost to plot-by-plot processing. We prove that the gate alone admits no finite approximation guarantee, even when every plot retains an eligible agent, and identify two incentive channels invisible to a static land activation count: score-advantaged agents win while understating their bids, and because the winning bid becomes an escalating floor, higher bids shorten tenure. Four mechanisms of increasing institutional cost, from a computation-only reassignment to transfer-free deferred acceptance, each close a different terms at different costs. On synthetic instances the gate is the largest source of forgone cultivation, and the strongest realignment raises cultivated hectare-years by nearly a quarter.
\end{abstract}


\newcommand{\BibTeX}{\rm B\kern-.05em{\sc i\kern-.025em b}\kern-.08em\TeX}

\begin{document}

%%% The following commands remove the headers in your paper. For final 
%%% papers, these will be inserted during the pagination process.

%\pagestyle{fancy}
%\fancyhead{}

%%% The next command prints the information defined in the preamble.

\maketitle 

%%%%%%%%%%%%%%%%%%%%%%%%%%%%%%%%%%%%%%%%%%%%%%%%%%%%%%%%%%%%%%%%%%%%%%%%

% \input{shorter_Version/intro_short}
% \input{related_work}
% \input{shorter_Version/related_work_short}
% \input{shorter_Version/model_short}
% \input{shorter_Version/diagnosis_short}
% \input{shorter_Version/mechanism_short}

\section{Introduction}
\label{sec:intro}
% \subsection{The Translation Problem}
Public policy objectives are stated in natural language, while the platforms built to implement them must optimize a precisely specified function. The translation is rarely automatic: an algorithm cannot optimize a sentence, so someone (an administrator, an engineer, or a vendor) must decide what the function scores. That decision is not forced by the stated objective, and different choices diverge sharply in what they reward.
 
We study this problem in NAWO-DHAN (New Agriculture Wealth Opportunities Driving Horticulture and Agribusiness Networking), the Kerala government's deployed platform for allocating fallow agricultural land to farmer groups. The underlying goal is to raise food production; the deployed objective is to maximize fallow land brought into cultivation, which we formalize as \emph{non-wastefulness}. The mechanism is a scoring auction awarding each plot to the group with the highest weighted combination of a verified technical score (experience, expertise, financial soundness) and a monetary bid (the per-acre annual floor payment to the landowner).
 
The translation looks reasonable: capable groups and higher bids are both desirable. We ask the sharper question of whether optimizing this score optimizes the stated objective. Once the mechanism is formalized the answer is \emph{no}, and the failure is not an implementation error. The mechanism is internally consistent and computes its score correctly; the score is an imperfect proxy, and an imperfect proxy, faithfully maximized, can systematically damage the objective it approximates.

A bare ``no'' helps no planner. What they need is \emph{where} the objective is lost and
\emph{which} design decision lost it, since different losses call for different and
differently expensive repairs. Our contribution is an instrument for that. Given a deployed
mechanism and a stated objective, we build a ladder of nested relaxations, each adding one
restriction the mechanism imposes, so the consecutive differences are nonnegative, telescope
to the whole shortfall, and charge each part of it to a single decision. Nothing in the
construction is particular to land: it fits any multi-round mechanism that screens
participants, restricts what may be listed, and asks for costly applications. NAWO-DHAN is
where we instantiate it, and the four mechanisms we propose show that the terms it separates
can be closed separately, at costs a planner can compare.

\subsection{The Setting}
Kerala holds roughly 1.03 lakh hectares\footnote{1 lakh $= 10^5$; 1 hectare $\approx$ 2.47
acres.} of fallow agricultural land, yet imports about 13.76 lakh tonnes of vegetables a
year and produces 26 lakh tonnes of fruit against a requirement of 40 lakh
\citep{kabco-eoi}. By the state's own assessment its zones and soils suffice for net export
\citep{kabco-eoi}, so the bottleneck is a missing market, not agronomy. Landowners are
disproportionately elderly, non-resident or employed outside agriculture, and Kerala's
tenancy history makes them reluctant to lease informally; FPOs, Kudumbashree units, SHGs and
agri-startups hold capital and expertise but no land. This two-sided allocation problem has
the ingredients of a mechanism design setting~\cite{nisan2001algorithmic,roth2002economist}.

NAWO-DHAN, operated by the Kerala Agro Business Company (KABCO), is the state's platform for
this market. Under its ``Farming as a Service'' contract the winning group cultivates a
registered plot under a Service Level Agreement, pays the landowner a floor that escalates
annually at rate $g$, and retains residual revenue; ownership never transfers. The platform
runs a rolling expression-of-interest process, with evaluation rounds roughly every fifteen
days, allocating within each round by the scoring auction above.

\subsection{Platform}
\label{sec:platform}
 
The following facts fix the model.\footnote{Drawn from G.O.(Rt) No.~914/2024/AGRI
\citep{go914}, the scheme's public EoI documentation, and a meeting with a KABCO official in
June 2026.}
Landowners register plots and are thereafter passive. On the other side are commercial
farmer groups, FPOs, SHGs, Kudumbashree units and startups, screened uniformly for
experience, expertise and financial soundness with no type given priority; the platform
first pairs farmers who have expertise but no capital with investor groups who have the
reverse, and we take those teams as formed and call each an \emph{agent}. The stated
objective is to maximize fallow land brought into cultivation, not welfare and not revenue.
 
The contract is a tripartite SLA among landowner, agent and KABCO \citep{go914}. The agent
bears all cultivation costs, chooses the crop, pays the landowner a fixed periodic amount
irrespective of yield and keeps the residual. Ownership does not transfer and no tenancy is
created. The term is set by the parties, the applicant declares a requested tenure, and
either side may exit on notice. The template's payment is fixed per period, but
supplementary agreements are permitted \citep{go914} and escalating installments are the
standard arrangement, used to draw landowners toward longer terms; we therefore model the
floor as escalating at an annual rate $g$, capped by the crop's productive life
(Section~\ref{sec:model}).
 
Allocation runs as a rolling EoI process with periodic rounds. Listed
plots receive EoIs, and each round applies a technical score, then a bid, then a composite
of the two. The minimum plot size is 10 acres, the winning bid becomes the contract's floor
payment, and the declared tenure is recorded but never enters the evaluation.
  
% ============================================================
% CONDENSED CONTRIBUTIONS (replaces contribution_short.tex)
% ------------------------------------------------------------
% Changes:
%  - Gate bullet reframed (revision item 6): "destroys" -> "admits no
%    finite approximation guarantee"; the Delta_gate parenthetical no
%    longer describes only the orphan route; the new proposition and
%    corollary are cited, with the empirically dominant route named.
%  - Mechanism names M0..M3 set in the paper's math style.
% intro_short.tex needs no edits for this revision.
% ============================================================

\subsection{Contributions}
Our subject is \emph{objective--mechanism mismatch}: a deployed mechanism optimizes a
quantity the platform never states as its objective, and provably damages the one it does.
Our contribution is an instrument for locating and pricing that mismatch, together with an
instantiation that shows what it recovers.
\begin{itemize}[leftmargin=*]
    \item \textbf{A decomposition instrument (Section~\ref{sec:diagnosis}).}
    Given a deployed mechanism and a stated objective, we construct a ladder of nested
    relaxations, each imposing one further restriction the mechanism applies. The
    consecutive differences are nonnegative, telescope to the entire shortfall, and are
    separately measurable. The construction is not specific to this platform: it applies to
    any multi-round allocation mechanism that screens participants, restricts what may be
    listed, and requires costly expressions of interest.

    \item \textbf{What the instrument finds here (Section~\ref{sec:diagnosis}).}
    Four terms: $\Delta_{\mathrm{size}}$ (sub-threshold plots excluded by design),
    $\Delta_{\mathrm{gate}}$ (land lost to the eligibility threshold, which
    Proposition~\ref{prop:gate-split} splits into orphaned plots and withdrawn capacity),
    $\Delta_{\mathrm{express}}$ (demand never expressed because filing an EoI is costly),
    and $\Delta_{\mathrm{coord}}$ (plots stranded by greedy plot-wise processing,
    Proposition~\ref{prop:coord}). Because of the gate, the mechanism admits no finite
    approximation guarantee (Theorem~\ref{thm:gate}), which no tuning repairs, and the
    impossibility persists even when every plot retains an eligible agent
    (Corollary~\ref{cor:no-orphan}) --- the withdrawn-capacity route that dominates in our
    experiments.

    \item \textbf{Two dynamic channels the static objective cannot see
    (Section~\ref{sec:diagnosis}).}
    An agent with a higher technical score can win while bidding below its rival, by a margin that grows with the score gap and the score's weight, depressing landowner floors (Theorem~\ref{thm:shading}); and since the winning bid becomes an escalating floor, higher bids shorten tenure
    (Theorem~\ref{thm:duration}). Both erode the objective over time while leaving activation
    counts intact.

    \item \textbf{Each term is separately closable (Section~\ref{sec:mechanisms}).}
    We order four repairs by institutional cost: $\mathcal{M}_0$, a computation-only
    round-level assignment; $\mathcal{M}_1$, a repaired score over verifiable expected
    output; $\mathcal{M}_2$, a production-weighted VCG mechanism; $\mathcal{M}_3$, a
    transfer-free deferred-acceptance design. The point is not that these mechanisms are
    new. It is that the decomposition tells a planner which of them is worth its cost,
    because each closes an identified term and the terms are measured separately
    (Section~\ref{sec:experiments}).
\end{itemize}

% ============================================================
% CONDENSED RELATED WORK (six paragraphs -> four)
% ------------------------------------------------------------
% Changes:
%  - "Deployed mechanisms" + "Social good and development" merged.
%  - "Proxies and misalignment" compressed to its contrast.
%  - "Scoring auctions" and "Endogenous duration" kept, lightly trimmed.
%  - "Results we build on" DELETED; its only citations not already at
%    point of use are patched into Section 5 (see patches at bottom).
% ============================================================

\section{Related Work}\label{sec:related}

\paragraph{Deployed mechanisms and social good.}
Redesigning fielded allocation rules is the founding move of market design
\citep{roth2002economist}, canonically in school choice, where the manipulable Boston
mechanism gave way to deferred acceptance \citep{abdulkadiroglu2003school}. We apply that
approach to a land platform, within the MD4SG agenda \citep{abebe2018mechanism} and
alongside deployed matching systems such as refugee resettlement
\citep{delacretaz2023matching}. Indian agricultural platforms have been studied mainly as
information services \citep{gandhi2007digital}; NAWO-DHAN's core artifact is an allocation
mechanism. The productivity cost of land misallocation and insecure tenure is well
documented \citep{adamopoulos2020land, goldstein2008profits}; the no-ownership-transfer SLA
answers that tenure anxiety, and every mechanism we propose keeps it.

\paragraph{Proxies and misalignment.}
Optimizing a proxy in place of its objective is a familiar failure: specification gaming
and reward hacking in AI safety \citep{amodei2016concrete, skalse2022defining}, a gap
between construct and measurement in responsible computing \citep{jacobs2021measurement,
obermeyer2019dissecting}, where the choice of objective is itself consequential
\citep{kleinberg2015prediction} and extends to public procurement \citep{raji2022fallacy},
and a distorted performance measure in contract theory \citep{baker1992incentive,
holmstrom1991multitask}. In each the proxy is a single quantity. Ours is a deployed
\emph{mechanism} with transfers and strategic agents, so the gap decomposes along its
pipeline into terms attributable to separate design decisions.

\paragraph{Scoring auctions.}
Scoring rules combining quality and price date to \citet{che1993design}, who showed
first-score rules are not truthful; \citet{asker2008properties, asker2010procurement}
treat multidimensional private information and \citet{papakonstantinou2017multi} uncertain
quality. Theorem~\ref{thm:shading} specializes this to the deployed linear rule; its
content is the explicit margin and its supply-side consequence, not the non-truthfulness.
The composite is the quality-and-cost-based selection standard in Indian and multilateral
procurement, so the diagnosis travels.

\paragraph{Endogenous duration.}
The nearest analog to Theorem~\ref{thm:duration} is the LPVR franchise auction
\citep{engel2001least}, where the bid is a revenue target and the concession ends once it
is collected; there the duration is the design, sharing demand risk between state and
concessionaire. Here it is an unintended distortion: the bid becomes an escalating floor
owed to a passive third party, and the winner's own exit sets the duration. The
scoring-auction literature, where the bid prices the contract but not the bidder's tenure,
has no counterpart.

\section{Model}
\label{sec:model}

An instance is $(I, F, C, \{q_i, a_i, C_i\}, \{\theta_j, D_j, C_j\}, \text{crop data})$ over
plots $I$, agents $F$ and crops $C$. Plot $i$ has area $a_i$ (acres), quality
$q_i \in (0,1]$ and feasible crops $C_i$; the platform lists only plots with
$a_i \ge \underline{a}$ (currently $10$ acres). Agent $j$ has capability
$\theta_j \in (0,1]$, management capacity $D_j$ and expertise $C_j$; a pair $(i\in I,j\in F)$ can grow
$C_{ij} = C_i \cap C_j$. Crop $c$ has natural horizon $T_c$ and a published per-acre yield
curve $y_c(q_i,\theta_j,t)$.

\subsection{Payoffs, Exit, and Value}
Per-acre gross revenue $R^c_{ij}(t)$ follows the sigmoid of crop growth
\citep{yin2003flexible}, specialized to the logistic case
(Appendix~\ref{app:exit}), with ceiling
$R^{c,\max}_{ij} = q_i\theta_j\bar{R}^c$, where $\bar{R}^c$ is crop $c$'s per-acre peak revenue on a plot of unit quality under an agent of unit capability; annual crops, which yield fully from the first year, are the special case of constant revenue. The ceiling is multiplicative in $(q_i,\theta_j)$, hence supermodular:
better operators extract disproportionately more from better land. Nothing below
depends on the functional form, only on $R^c_{ij}(t) \le R^{c,\max}_{ij}$.

The landowner receives an escalating floor $G_t = G_0(1+g)^t$, where $G_0$ is the
first-year floor set at allocation, reflecting the platform's supplementary payment
agreements, so the agent's per-acre surplus in year $t$ is
$\pi^c_{ij}(t) = R^c_{ij}(t) - G_0(1+g)^t - \kappa_{ij}$, with $\kappa_{ij}$ a private
operating cost. Revenue is bounded while the floor grows without bound, so every
contract has a finite profitable horizon. The SLA permits early exit: given a
minimum-profit threshold $\bar\pi_j \ge 0$, the exit year $T^{*,c}$ is the \emph{last}
$t \in [0, T_c-1]$ with $\pi^c_{ij}(t) \ge \bar\pi_j$ --- a maximum rather than a first
crossing, since perennial surplus is negative during establishment. Both $\kappa_{ij}$
and $\bar\pi_j$ may vary with the pair and crop; nothing below depends on their form.
Years are indexed from $0$, so $T^{*,c}$ is the last year farmed; $T^{*,c} = \varnothing$
when no year qualifies, the crop then not viable at floor $G_0$. When revenue is
constant in $t$ (annual crops, and perennials once revenue has plateaued), writing
$N^c_{ij} \equiv R^c_{ij} - \kappa_{ij} - \bar\pi_j$ for the largest floor the agent
will sustain, the exit year has the closed form
$T^{*,c} = \min\{\, T_c-1,\ \lfloor \ln(N^c_{ij}/G_0)/\ln(1+g) \rfloor \,\}$
for $0 < G_0 \le N^c_{ij}$, so tenure is non-increasing in the
floor.\footnote{Appendix~\ref{app:exit} gives the derivation, the three floor regimes,
and the $G_0 = 0$ case.}

The agent's per-acre value is discounted surplus under its best compatible crop,
\begin{equation}
 V_{ij} = \max_{c \in C_{ij}} \sum_{t=0}^{T^{*,c}} \delta^t \pi^c_{ij}(t),
 \label{eq:value}
\end{equation}
with $\delta \in (0,1)$, an empty sum when no crop is viable; $V_{ij}$ is strictly
decreasing in $G_0$ wherever some crop remains viable, and continuous when
$\bar\pi_j = 0$ (otherwise it drops discretely as the exit year falls). Crop choice
is contractually the agent's, which is what the outer maximum represents.

\subsection{Information and Verifiability}
\textit{Verified}: plot attributes $(q_i, a_i, C_i)$, agent capability $\theta_j$ and
expertise $C_j$, crop data, discount factor $\delta$. \textit{Declared, unverified}: management capacity $D_j$ and
requested tenure. \textit{Private, undeclared}: operating cost $\kappa_{ij}$, exit threshold
$\bar\pi_j$, and hence the value $V_{ij}$. Separately, each
mechanism solicits a \emph{message} about $V_{ij}$: a bid under $M_{\mathrm{dep}}$, $\mathcal{M}_0$ and
$\mathcal{M}_1$; a reported valuation under $\mathcal{M}_2$; a preference list under
$\mathcal{M}_3$. The incentive analysis turns on what each message reveals.

\subsection{The Policy Objective}
\label{subsec:policy_obj}
Let $F_i = \{ j\in F : V_{ij}|_{G_0 = 0} > 0 \}$ be the revenue-feasible agents for plot $i$,
tested at zero floor over the crop's natural term because perennials are loss-making
during establishment. Let $I^+ = \{ i \in I : F_i \neq \emptyset\}$.
The policy objective is
\begin{align}
 \mathrm{NW\text{-}OPT}:\quad
 \max_{x,z}\quad &\sum_{i \in I^+} a_i z_i
 \label{eq:NWOPT}\\
 \mathrm{s.t.}\quad
 \sum_j x_{ij} \le 1\ \forall i,\notag \quad & \sum_i x_{ij}a_i \le D_j\ \forall j,\notag\\
x_{ij}=0 \ \forall j \notin F_i, \quad \notag x_{ij} \le z_i \le \sum_j x_{ij}, &
\quad x_{ij},z_{i} \in \{0,1\},\notag
\end{align}
where $z_i$ indicates cultivation, so the objective counts cultivated acreage only. The
optimal value is $\mathrm{OPT_{NW}}$.

Separately, expected food output for $(i,j,c)$ is
\begin{equation}
Q_{ijc} = a_i \sum_{t=0}^{T_c - 1} y_c(q_i, \theta_j, t).
\label{eq:Qijc}
\end{equation}
The sum runs to the crop's natural term rather than the endogenous exit year, because $Q$ is
a planner-side score and must not depend on the floor the mechanism itself sets. Write
$Q_{ij} = \max_{c \in C_{ij}} Q_{ijc}$ and rescaled as $\widehat Q_{ij} = Q_{ij}/\max_{k,l} Q_{kl}$.
Since $y_c$ depends only on verified $(q_i,\theta_j)$ and published crop data, no agent
report can move $Q$, and no result below depends on its calibration.

\subsection{The Deployed Mechanism}
\label{subsec:deployed}

\begin{definition}[Deployed mechanism $M_{\mathrm{dep}}$]
\label{def:mdep}
\textbf{Stage 1 (screening).} Agent $j$ receives a technical score
$\tau_j = w_E E_j + w_X X_j + w_S S_j$ from experience, expertise and financial soundness,
with platform-set weights summing to one. Agents with $\tau_j < \bar\tau$ are removed before
any bids are submitted. The platform re-screens each round, but $\tau_j$ does not change
between rounds, so per-round and one-off screening give the same admissible sets.

\textbf{Stage 2 (rounds).} In round $r$ the set $L_r$ of unallocated listable plots is
listed. Surviving agents submit EoIs with bid $b_{ij} \ge 0$, the per-acre annual floor the
agent commits to paying, normalized to $[0,1]$ as $\hat b_{ij} = b_{ij}/b_{\max}$ against a platform-set
cap; bids are quoted per acre-year, so one cap serves every plot. An agent may bid on
several plots in a round. Admissible expressed demand is
$\mathcal{E}_r = \{(i,j): i \in L_r,\, j \text{ submitted an EoI for } i,\, j \in F_i\}$, and
plot $i$ is awarded to
\begin{equation}
 j^*(i) = \arg\max_{j:\,(i,j)\in\mathcal{E}_r} \Phi_{ij},\quad
 \Phi_{ij} = \lambda\tau_j + (1-\lambda)\hat b_{ij}, \quad \lambda \in (0,1),
 \label{eq:composite}
\end{equation}
ties broken toward the higher bid, agents without remaining capacity for $a_i$ skipped. The
winning bid becomes the contract floor, $G_0 = b_{ij^*}$.
\end{definition}

Two agent attributes must be kept apart. Capability $\theta_j$ is
productive: it enters revenue and yield and is verified by field
assessment. The technical score $\tau_j$ is administrative, used only
for screening. The two may be correlated, but neither determines the
other. The gate screens on $\tau_j$, while feasibility depends on
$\theta_j$, plot quality and cost, so an agent can be feasible yet
gated (Theorem~\ref{thm:gate}).

\begin{definition}[Truthful reporting]
Agent $j$ reports \emph{truthfully} on plot $i$ if
$b_{ij} = \bar G_{ij} := \sup\{\, b \ge 0 : V_{ij}(G_0 = b) > 0 \,\}$, the supremum of the per-acre
floor at which taking the plot remains individually rational.
\end{definition}

The threshold is positive and finite for every $j \in F_i$. Truthful
reporting is a benchmark, not a prediction: it is the bid under which
$(1-\lambda)\hat b_{ij}$ measures willingness to pay, and
Theorem~\ref{thm:shading} shows the mechanism does not elicit it.

$M_{\mathrm{dep}}$ maximizes $\Phi_{ij}$ by construction. Whether that maximizes $\sum_{i\in I^+} a_i z_i$ is the question the rest of the paper answers.

\section{Diagnosis}
\label{sec:diagnosis}

\begin{proposition}[Conditional non-wastefulness]
\label{prop:conditional}
In any round $r$, every plot $i \in L_r$ with at least one admissible EoI in
$\mathcal{E}_r$ is allocated by $M_{\mathrm{dep}}$, provided that each agent's remaining capacity at the start of the round is at least the total area of the plots on which it holds the
highest composite score.
\end{proposition}

The guarantee is real but conditional: it needs plots to receive EoIs and capacities not to
bind, and the decomposition measures how far those conditions fail.

\subsection{Four-Term Decomposition}
\label{sec:decomp}
The gap between the policy objective and what $M_{\mathrm{dep}}$ achieves telescopes when
restrictions are added one at a time. Let $B_0 = \mathrm{OPT_{NW}}$ (all of $I^+$, all
feasible pairs); $B_1$ restrict to listable plots ($a_i \ge \underline{a}$); $B_2$ further
to gate-passing agents ($\tau_j \ge \bar\tau$); $B_3$ further to expressed demand $\bar{\mathcal{E}} = \bigcup_r \mathcal{E}_r$;
and $B_4 = \mathrm{NW}(M_{\mathrm{dep}})$. Each restriction is a way the proxy diverges
from the policy, so
\begin{equation}
 B_0 - B_4 =
 \underbrace{B_0 - B_1}_{\Delta_{\mathrm{size}}} +
 \underbrace{B_1 - B_2}_{\Delta_{\mathrm{gate}}} +
 \underbrace{B_2 - B_3}_{\Delta_{\mathrm{express}}} +
 \underbrace{B_3 - B_4}_{\Delta_{\mathrm{coord}}},
 \label{eq:decomp}
\end{equation}
with every term nonnegative.

Three properties make this an instrument rather than an accounting identity, and none
depends on the setting. Each $B_{k+1}$ is attained within $B_k$'s feasible region, so the sequence is
monotone and the differences are signed. Each restriction is one
design decision a planner can separately revisit, so a term names something changeable
rather than a residual. And the restrictions are nested, so the terms are additive and
measurable one at a time on the same instance, which is what lets
Section~\ref{sec:experiments} report all four and compare the repairs that close them. The
order of the rungs is largely forced rather than chosen: an expression of interest can
only be filed by a screened agent on a listed plot, and $\Delta_{\mathrm{coord}}$ is measured
against the mechanism's own outcome, so only the first two rungs can be interchanged. Their
joint cost $\Delta_{\mathrm{size}} + \Delta_{\mathrm{gate}}$ is the same in either order; the
split between them is not, and we impose the listing rule first because it depends on plot
attributes alone.

\paragraph{$\Delta_{\mathrm{size}}$ (plot size).}
The 10-acre minimum proxies for ``commercial scale,'' but fallow land does not come in neat
multiples: sub-threshold parcels are excluded entirely, though the objective covers all
fallow land. Pre-bundling adjacent parcels is the direct remedy.

\paragraph{$\Delta_{\mathrm{gate}}$ (eligibility).}
The threshold $\bar\tau$ proxies for ``sufficiently capable group.'' But some plots are
viable only for groups near the threshold, competent enough to generate surplus on that land
while scoring just below $\bar\tau$. Raising $\bar\tau$ to improve average quality
simultaneously orphans the plots those groups were the only viable match for.

\begin{theorem}[The gate admits no finite approximation guarantee]
\label{thm:gate} Let $O = \{\, i \in I^+ : a_i \ge \underline{a},\ \max_{j \in F_i} \tau_j <
\bar\tau \,\}$ be the listable, feasible plots whose every revenue-feasible agent is
excluded by the threshold. Then (i) $\Delta_{\mathrm{gate}} \ge \sum_{i \in O} a_i$ whenever
the gated agents' capacities jointly accommodate $O$; and (ii) for every $k \in \mathbb{N}$
there is an instance with $\mathrm{OPT_{NW}} = k\underline{a}$ on which
$\mathrm{NW}(M_{\mathrm{dep}}) = 0$, so
\[
  \inf_{\,\mathcal{I}\,:\,\mathrm{OPT_{NW}}(\mathcal{I}) > 0}\;
  \frac{\mathrm{NW}(M_{\mathrm{dep}};\mathcal{I})}{\mathrm{OPT_{NW}}(\mathcal{I})} = 0 .
\]
Since the exclusion occurs at Stage~1, before any bid is submitted, no choice of $\lambda$,
tie-breaking rule, or bidding behavior recovers a bounded ratio.
\end{theorem}

Theorem~\ref{thm:gate} runs through \emph{orphaning}: plots whose every feasible agent is
screened out. A second route needs no orphan at all: removing gated agents also withdraws
their capacity from plots that still have eligible partners. The two routes are separable
components, by one further rung between $B_1$ and $B_2$. Let
$B_{1'}$ be the $B_1$ program on the listable plots minus $O$, with all agents admitted;
since no plot in $O$ has an eligible agent, $B_2$ is unchanged by deleting $O$, and
$B_1 \ge B_{1'} \ge B_2$.

\begin{proposition}[Orphaning and withdrawn capacity]
\label{prop:gate-split}
Let $\mathcal{G} = \{j : \tau_j < \bar\tau\}$ and $\mathcal{S} = F \setminus \mathcal{G}$. With
$\Delta_{\mathrm{orph}} := B_1 - B_{1'}$ and
$\Delta_{\mathrm{cap}} := B_{1'} - B_2$:
(i) $\Delta_{\mathrm{gate}} = \Delta_{\mathrm{orph}} + \Delta_{\mathrm{cap}}$, both
nonnegative, nested, and separately measurable at the cost of one additional solve;
(ii) $\Delta_{\mathrm{orph}} \le \sum_{i \in O} a_i$, with equality when the gated agents'
capacities accommodate $O$ jointly with their assignments in some optimal $B_{1'}$
solution; and
(iii) $\max\{0,\, B_{1'} - \sum_{j \in \mathcal{S}} D_j\} \le \Delta_{\mathrm{cap}} \le
\sum_{j \in \mathcal{G}} D_j$.
\end{proposition}

\begin{corollary}
\label{cor:no-orphan}
The infimum of Theorem~\ref{thm:gate}(ii) is zero already over instances with
$O = \emptyset$: one eligible agent of capacity below $\underline{a}$, feasible for every plot,
leaves every plot partnered yet nothing allocatable, with no condition on the gated
agents' capacities.
\end{corollary}

\begin{remark}
\label{rem:gate}
Neither route is pathological here: SHG and Kudumbashree units sit near the threshold, and
marginal plots are disproportionately the ones only such groups find viable, while eligible
FPOs' capacity is already committed. The components also answer to different levers:
$\Delta_{\mathrm{orph}}$ is closed only by lowering $\bar\tau$ or removing the gate, while
$\Delta_{\mathrm{cap}}$ is additionally closable from the demand side, e.g.\ by admitting
gated groups under performance bonds (Section~\ref{sec:bonds}). Finally, raising
$\bar\tau$ to favor ``quality'' grows $O$, while raising $\lambda$ enlarges the
misreporting margin of Theorem~\ref{thm:shading} for the agents who remain.
\end{remark}

\paragraph{$\Delta_{\mathrm{express}}$ (expressed demand).}
Filing an EoI is costly, so agents apply only to their best few plots, and
a feasible marginal plot may receive none in any round. The rolling cadence
mitigates but does not eliminate this: a plot that agents consistently find
unattractive is passed over every round.

\paragraph{$\Delta_{\mathrm{coord}}$ (greedy assignment).}
Even among plots with EoIs, the mechanism awards plots one at a time in a
fixed order, ignoring later plots in the round. A strong agent that wins
early may exhaust its capacity, stranding a plot that a round-level
assignment over the same EoIs would have activated.

\begin{proposition}[Plot-wise selection is not round-optimal]
\label{prop:coord}
For every fixed processing order there are rounds on which $M_{\mathrm{dep}}$ activates
strictly less area than the optimal assignment over the same $\mathcal{E}_r$; an instance with two plots and
two agents suffices.
\end{proposition}

Unlike the other three terms, $\Delta_{\mathrm{coord}}$ costs nothing strategic to
eliminate. Section~\ref{sec:mechanisms} closes its within-round component by changing only
the platform's internal computation; the cross-round residual is the price of the rolling
cadence itself (Remark~\ref{rem:cadence})\footnote{Proofs of the results in Sections \ref{sec:diagnosis} and \ref{sec:mechanisms} are in
Appendix~\ref{app:proofs}}.

\subsection{Two Dynamic Channels}
The decomposition is a static snapshot. The mismatch also compounds through two incentive
channels the objective~\eqref{eq:NWOPT} cannot see, because it counts activation but not its
duration.

\paragraph{Channel I: the bid proxies for value, so agents understate it.}

\begin{theorem}[Margin for misreporting]
\label{thm:shading}
Fix plot $i$ in round $r$ and hold rivals' bids fixed. Agent $j$ wins iff
$\hat b_{ij} > \max_{k \neq j} \{ \hat b_{ik} - \tfrac{\lambda}{1-\lambda}(\tau_j -
\tau_k) \}$. Let $j'$ be the maximizing rival and $\Delta\tau = \tau_j - \tau_{j'}$. If
$\Delta\tau > 0$, agent $j$ wins with bids strictly below $\hat b_{ij'}$, understating its
bid by up to $\min\{\hat b_{ij'},\, \tfrac{\lambda}{1-\lambda}\Delta\tau\}$, and winning at a
bid of zero when $\tfrac{\lambda}{1-\lambda}\Delta\tau > \hat b_{ij'}$. The margin is
strictly increasing in $\lambda$ and in $\Delta\tau$, so $M_{\mathrm{dep}}$ does not
implement truthful reporting and the profitable deviation is available precisely to the
agents with the largest score advantage.
\end{theorem}

Since the winning bid is the landowner's payment, higher-scoring agents can win while paying landowners less. The weight $\lambda$ is not a neutral quality-price tradeoff but a transfer
dial, worth $b_{\max}\cdot\tfrac{\lambda}{1-\lambda}$ rupees per acre-year per unit of score
advantage. Depressed floors discourage future listings, so the manipulation attacks
non-wastefulness through supply erosion.

\paragraph{Channel II: the winning bid controls the winner's own tenure.}

\begin{theorem}[Bid--duration coupling]\label{thm:duration}\label{thm:coupling}
Fix $(i,j)$ and crop $c$ with $T_c \ge 2$, and treat $T^{*,c}$ as real-valued.
Suppose the exit is interior, occurring before the crop's natural term ends,
so that $\pi^c_{ij}(T^{*,c}) = \bar\pi_j$ with $\dot\pi^c_{ij}(T^{*,c}) < 0$,
where $\dot\pi^c_{ij} = \partial \pi^c_{ij}/\partial t$. Then
\[
  \frac{\partial T^{*,c}}{\partial G_0}
  = \frac{(1+g)^{T^{*,c}}}{\dot\pi^c_{ij}(T^{*,c})} < 0,
  \qquad G_0 = b_{i j^*},
\]
so the winner's exit year strictly decreases in its own winning bid. Under constant revenue this equals $-1/(G_0\ln(1+g))$, the derivative
of $\ln(N^c_{ij}/G_0)/\ln(1+g)$ in~\eqref{eq:Tstar_closed}
(Appendix~\ref{app:exit}).
\end{theorem}

\begin{remark}
\label{rem:duration}
The static objective counts whether a plot is activated, but a plot farmed for one year and
returned to fallow is not the same as a plot farmed for ten, which is why
Section~\ref{sec:experiments} reports hectare-years. The coupling is inactive at floors low
enough for the contract to run its natural term, so the pathology belongs to
\emph{competitive} bidding. Theorems~\ref{thm:shading} and~\ref{thm:duration} pull in
opposite directions --- understatement lowers floors and lengthens tenure, escalation the
reverse --- and which dominates is empirical.
\end{remark}

\paragraph{Summary.}
The deployed mechanism is not broken; it does exactly what its scoring function asks. The
problem is that the function is built from four proxies, for commercial land, capable
agents, expressed demand and desirability, and each misfires differently.
Equation~\eqref{eq:decomp}, refined by Proposition~\ref{prop:gate-split}, and
Theorems~\ref{thm:shading} and~\ref{thm:duration} give seven measures of the divergence:
four static terms, the gate's two components, and two dynamic channels.
% ============================================================
% CONDENSED SECTION 5 (replaces mechanism_short.tex)
% ------------------------------------------------------------
% Changes:
%  - Intro: two short paragraphs merged.
%  - M2: Groves payment display (old eq:groves) moved to Appendix B
%    (block at bottom); definition now cites Clarke-pivot payments.
%    Dispersal PATCH 1 applied: VCG trio cited at the Roberts sentence.
%  - M3: dispersal PATCH 2 applied (Cramton at combinatorial winner
%    determination); contiguity paragraph trimmed.
%  - M1: pre-bundling partial-closure passage trimmed.
%  - Remarks rem:cadence and rem:dynamic trimmed (~1/3 each), all
%    caveats retained.
%  - Table tab:designs: gate column note updated for
%    Prop.~gate-split (both components zero by construction for
%    M2/M3); "no apx." note now cites the corollary too.
% APPENDIX B must gain: the eq:groves display (bottom of this file);
% the appendix proof of prop:m2 references it, so keep the label.
% ============================================================

\section{Realigned Mechanisms}\label{sec:mechanisms}

The platform's stated objective, land brought under cultivation, is itself
a proxy: the deficit that motivates it is food output. We give four
mechanisms in increasing institutional cost, and Table~\ref{tab:designs}
maps them to the terms of the diagnosis. $\mathcal{M}_0$ changes only the
platform's internal computation; $\mathcal{M}_1$--$\mathcal{M}_3$ also use
the output measure $Q_{ij}$ of Section~\ref{subsec:policy_obj}, as a scoring
target ($\mathcal{M}_1$), an augmented objective ($\mathcal{M}_2$) and a
priority order ($\mathcal{M}_3$). Since $Q_{ij}$ is computed from verified
attributes alone, no report can move it, so none of these uses opens a new
manipulation channel. $\mathcal{M}_2$ and $\mathcal{M}_3$ carry incentive
guarantees; because the platform allocates in rounds, we first fix what
those guarantees range over.

\begin{definition}[Per-round dominant-strategy incentive compatibility]
\label{def:roundDSIC}
Fix a round $r$ and the state entering it: the listed set $L_r$, the agents
present, the capacities $D^r = (D^r_k)_{k \in F}$ remaining after earlier
contracts, and all verified attributes. Agent $j$'s \emph{round payoff} is
the value to $j$, at each contract's floor, of what it is awarded in round
$r$, minus any payment the mechanism charges $j$. The mechanism is
\emph{per-round DSIC} if, for every such state, every agent $j$, every
private type of $j$ and every report profile of the others, reporting
truthfully maximizes $j$'s round payoff.
\end{definition}

\subsection{\texorpdfstring{$\mathcal{M}_0$}{M0}: Round-Level Assignment}\label{sec:m0}

\begin{definition}[$\mathcal{M}_0$]\label{def:m0}
$\mathcal{M}_0$ retains Stage~1 and every rule of $M_{\mathrm{dep}}$ visible to agents:
eligibility, scoring, bidding, payments, and the bid-as-floor link. It changes only the
within-round computation, selecting the assignment maximizing activated area,
\begin{align*}
\max_{x} \sum_{i \in L_r} a_i \, z_i
  \quad \text{s.t.} & \quad x_{ij} = 0 \;\; \forall (i,j) \notin \mathcal{E}_r, \\
  & \textstyle\sum_i x_{ij} a_i \le D^r_j \;\; \forall j, \;\;
  x_{ij} \le z_i \le \textstyle\sum_j x_{ij},
\end{align*}
with composite scores $\Phi_{ij}$ as secondary objective and tie-break.
\end{definition}

\begin{proposition}[Within-round optimality]\label{prop:m0}
In every round, conditional on the capacities available at its start, $\mathcal{M}_0$
activates the maximum area achievable over $\mathcal{E}_r$; on a single-round instance $\Delta_{\mathrm{coord}} = 0$, and on the
instance of Proposition~\ref{prop:coord} $\mathcal{M}_0$ activates both plots.
Because no report is used differently, Theorems~\ref{thm:shading}
and~\ref{thm:coupling} persist verbatim.
\end{proposition}

\begin{remark}[The cadence residual]\label{rem:cadence}
Round-level optimality is not hindsight optimality: spending a large
agent's capacity on two small plots now can strand a larger plot listed
later, where $M_{\mathrm{dep}}$ might have stranded a small one instead.
This residual belongs to the rolling cadence, not to within-round
greediness, and closing it requires pooling demand across rounds.
Section~\ref{sec:experiments} measures it as the
$\Delta_{\mathrm{coord}}$ left by $\mathcal{M}_0$ and $\mathcal{M}_1$,
which are optimal within each round.
\end{remark}

$\mathcal{M}_0$ is not Pareto-neutral for landowners: rerouting a strong
agent can lower the floor on a contested plot to activate another. It is
nonetheless the cheapest repair, invisible to agents and needing no rule
change; the round-level problem is a generalized assignment problem,
solved in seconds at the sizes of Section~\ref{sec:experiments}.
$\mathcal{M}_1$ inherits this assignment, and with it its
$\Delta_{\mathrm{coord}}$ entry in Table~\ref{tab:designs}.

\subsection{\texorpdfstring{$\mathcal{M}_1$}{M1}: Repaired Score}\label{sec:repair}

A scoring auction rewards what its score measures~\citep{che1993design}.
$M_{\mathrm{dep}}$'s score combines an administrative rating with landowner revenue, and neither is output. The minimal repair keeps the pipeline and replaces the technical score with expected output.

\begin{definition}[$\mathcal{M}_1$]\label{def:m1}
$\mathcal{M}_1$ retains Stage~1 and the round structure, with round-level
assignment as in $\mathcal{M}_0$, and replaces the composite by
\begin{equation}\label{eq:m1score}
  \Phi'_{ij} = \lambda' \widehat Q_{ij} + (1-\lambda')\,\hat b_{ij},
  \qquad \lambda' \in (0,1) \text{ near } 1,
\end{equation}
subject to the reserve $b_{ij} \ge \varphi(q_i)$, where $\varphi$ is a
platform-set per-acre floor that depends only on verified plot attributes
(linear in $q_i$ in our experiments, Appendix~\ref{app:phi}).
\end{definition}

\begin{lemma}[Bids decide only near-ties]
\label{lem:nearties}
Under~\eqref{eq:m1score}, agent $k$ outranks $j$ on plot $i$ while
$\widehat Q_{ij} > \widehat Q_{ik}$ only if
$\widehat Q_{ij} - \widehat Q_{ik} < \tfrac{1-\lambda'}{\lambda'}$. If the gap is at least
that, no pair of admissible bids reverses the ranking; as $\lambda' \to 1$ the threshold
vanishes.
\end{lemma}

By the algebra of Theorem~\ref{thm:shading}, an agent with output
advantage $\Delta\widehat Q$ can bid up to
$\tfrac{\lambda'}{1-\lambda'}\Delta\widehat Q$ below its rival and still
win, a margin that can exceed $M_{\mathrm{dep}}$'s. The repair's value lies
elsewhere: $\widehat Q_{ij}$ is computed from verified attributes, so by
Lemma~\ref{lem:nearties} bids affect the allocation only within near-ties
of width $(1-\lambda')/\lambda'$, and misreporting changes revenue, not who
farms. Outside near-ties a lower bid never loses the plot, so the winner
bids the minimum; the reserve therefore sets landowner revenue and is
essential.

Because $\mathcal{M}_1$'s score barely rewards high bids, competitive
escalation of $G_0$ largely disappears and the duration distortion of
Theorem~\ref{thm:coupling} shrinks. The coupling itself remains, since the
floor still escalates. $\mathcal{M}_1$ leaves screening, the EoI process
and the listing rule unchanged, so the gate, $\Delta_{\mathrm{express}}$
and $\Delta_{\mathrm{size}}$ remain open. Any of the four mechanisms can
reduce $\Delta_{\mathrm{size}}$ by changing the listing rule: lowering
$\underline a$, or pre-bundling sub-threshold parcels, as our experiments
do for $\mathcal{M}_2$ and $\mathcal{M}_3$. Pre-bundling cannot close the
term, since geographically isolated parcels stay unlistable under every
mechanism; hence ``reduced'' in Table~\ref{tab:designs}.

\subsection{\texorpdfstring{$\mathcal{M}_2$}{M2}: Production-Weighted VCG}\label{sec:wvcg}

VCG~\citep{vickrey1961counterspeculation, clarke1971multipart, groves1973incentives} is DSIC
for welfare, but dominant-strategy truthfulness does not require maximizing raw reported
welfare: Roberts' characterization~\citep{roberts1979characterization} identifies affine
maximizers as DSIC-implementable, which is exactly the room a production weight needs.

\begin{definition}[$\mathcal{M}_2$]\label{def:m2}
There is no eligibility gate; qualification enters only through the verified $\theta_j$
inside $Q$. Each agent reports a valuation $\hat v_j$ over the bundles it expressed
interest in, net of each plot's floor $G_0 = \varphi(q_i)$ (Definition~\ref{def:m1});
the empty bundle is valued at zero. The allocation rule is the affine maximizer
\begin{equation}\label{eq:affine}
  f(\hat v) \in \arg\max_{x \in X} \textstyle\sum_j \hat v_j(x) + \mu Q(x),
\end{equation}
over feasible allocations $X$ (each plot to at most one agent, each agent within
$D^r_j$), where $Q(x) = \sum x_{ij} Q_{ij}$ is expected output from verified attributes;
Clarke-pivot payments $p_j$, paid once at allocation, are computed against the
$\mu$-weighted objective (Appendix~\ref{app:proofs}, \eqref{eq:groves}).
\end{definition}

\begin{proposition}[Properties of $\mathcal{M}_2$]\label{prop:m2}
Suppose each agent expresses only bundles of nonnegative net reported value and the rule
assigns only expressed bundles. Then (i)~truthful reporting is weakly dominant, in the
per-round sense of Definition~\ref{def:roundDSIC}; (ii)~$p_j \ge 0$, so the mechanism runs no
deficit; (iii)~truthful participation is individually rational; and (iv)~$B_1 = B_2$, hence
$\Delta_{\mathrm{gate}} = 0$.
\end{proposition}

The nonnegativity hypothesis matters: without it, a large $\mu$ could
assign an agent a negative-value bundle for its output, forcing it to farm
at a loss. Since agents express only bundles they want and the rule
assigns only expressed bundles, as the EoI pipeline already does, no agent
is handed a loss, though $\Delta_{\mathrm{express}}$ remains. The weight
$\mu$ is the surplus value of a tonne of expected output; a crop-specific
$\mu$ encodes the import-substitution goal. Because $\varphi$ fixes the
floor, competition cannot raise $G_0$: the floor still escalates, but
Theorem~\ref{thm:coupling}'s coupling of bid and tenure does not arise.

\subsection{\texorpdfstring{$\mathcal{M}_3$}{M3}: Transfer-Free DA}\label{sec:da}
If output is estimable from verified data, allocation can proceed without
competitive transfers, though agents then reveal only rankings.

\begin{definition}[$\mathcal{M}_3$]\label{def:m3}
(i)~Plot $i$'s priority order ranks agents by $Q_{ij}$, qualification
entering through $\theta_j$ (no gate). (ii)~Agents submit preference lists
ranked by $V_{ij}$. (iii)~Each round runs a separate agent-proposing
deferred acceptance~\citep{gale1962college} over the listed items, awarding
each agent at most one item within its remaining capacity $D^r_j$; awards
are final, and agents may win more in later rounds. (iv)~Floors are
$G_0 = \varphi(q_i)$ (Definition~\ref{def:m1}).
\end{definition}

\begin{proposition}\label{prop:m3}
Within a round, the outcome of $\mathcal{M}_3$ is stable with respect to
the production priorities, and reporting the submitted list in true order
is dominant in the sense of Definition~\ref{def:roundDSIC}. The floor is
exogenous to reports, so Theorems~\ref{thm:shading}
and~\ref{thm:coupling} do not apply, and every plot in $I^+$ has a
nonempty priority list, closing the gap of Theorem~\ref{thm:gate} up to
capacities.
\end{proposition}

Stability and dominance are the classical properties of agent-proposing
deferred acceptance under unit demand~\citep{gale1962college,roth1990two},
which the one-award rule secures: knapsack capacities over parcels of
differing size induce non-substitutable preferences, under which
proposing-side strategyproofness fails in general~\citep{roth1990two} and,
with complementarities, a stable matching may not exist. Contiguity is
therefore left to $\mathcal{M}_2$'s combinatorial winner
determination~\citep{cramton2006combinatorial} or to pre-bundling, which
also restores the throughput the one-item rule costs, since a composite
counts as one item; Section~\ref{sec:experiments} measures this against
$\mathcal{M}_3$ without bundling. Dominance concerns a list's order, not
its membership: truncation remains a deviation, and we fix membership by a
cost-motivated rule, each agent's highest-valued plots up to the EoI
budget.

\begin{remark}[The incentive guarantees are within-round]
\label{rem:dynamic}
Propositions~\ref{prop:m2} and~\ref{prop:m3} hold within a round: an award
consumes capacity with option value, so an agent may gain by declining its
top plot to await a better one, the incentive counterpart of
Remark~\ref{rem:cadence}. Characterizing this dynamic margin is open;
$M_{\mathrm{dep}}$ has no guarantee at either horizon, so the comparison in
Section~\ref{sec:experiments} is unaffected.
\end{remark}

$\mathcal{M}_3$ pays for its guarantees in information: its priorities rest
entirely on $Q_{ij}$, which enters $\mathcal{M}_2$ only through $\mu$, so
estimation errors misallocate; as in $\mathcal{M}_2$, rents are fixed by
plot quality, not competition. Lists relocate, not abolish, the expression
burden, since ranking is costly and constrained lists invite
manipulation~\citep{calsamiglia2010constrained}, so
$\Delta_{\mathrm{express}}$ becomes purely truncation loss. Beyond
truncation, only $D_j$ stays manipulable, which bonds address.

\subsection{Performance bonds}\label{sec:bonds}

Cultivation is observable after the fact, so a deposit forfeited on
non-cultivation composes with all four mechanisms. It deters overstating
capacity, which no mechanism verifies, since winning land one cannot farm
forfeits the deposit. It also guards against default: under
$\mathcal{M}_2$ and $\mathcal{M}_3$ it replaces the screening the gate
provided, and under the gated mechanisms it lets the platform relax the
gate and recover withdrawn capacity (Remark~\ref{rem:gate}).
Performance securities are standard in Indian public procurement, so the
instrument is administratively native; we do not model it in
Section~\ref{sec:experiments}.

\begin{table}
\caption{Which gaps each mechanism closes; entries for $\mathcal{M}_1$ are
cumulative over $\mathcal{M}_0$'s round-level assignment.}
\label{tab:designs}
\centering
\footnotesize
\setlength{\tabcolsep}{2pt}
\begin{tabular}{lcccccc}
\toprule
Mechanism & $\Delta_{\mathrm{coord}}$ & $\Delta_{\mathrm{gate}}$ &
$\Delta_{\mathrm{express}}$ & $\Delta_{\mathrm{size}}$ & Misreporting & Duration\\
\midrule
$M_{\mathrm{dep}}$ (deployed) & $>0$ & no apx. & $>0$ & $>0$ & yes & yes\\
$\mathcal{M}_0$ round assign. & $0^{\ddagger\flat}$ & no apx. & $>0$ & $>0$ & yes & yes\\
$\mathcal{M}_1$ repaired score & $0^{\ddagger\flat}$ & no apx. & $>0$ & $>0$ &
revenue$^{\S}$ & reduced\\
$\mathcal{M}_2$ prod.-wtd.\ VCG & $>0^{\flat\|}$ & $0$ & trunc. & reduced$^{\dagger}$ & none$^{\P}$ & none\\
$\mathcal{M}_3$ DA + formula & $>0^{\flat\|}$ & $0$ & trunc. & reduced$^{\dagger}$ & none$^{\P}$ & none\\
\bottomrule
\end{tabular}
\raggedright
\\
\vspace{2pt}
\footnotesize $0$: absent by construction (for $\mathcal{M}_2$, $\mathcal{M}_3$ this
covers both components of Proposition~\ref{prop:gate-split}). ``no apx.'':
Theorem~\ref{thm:gate} and Corollary~\ref{cor:no-orphan}.
$\ddagger$: within round; the cross-round residual is Remark~\ref{rem:cadence}. $\flat$: against that mechanism's own $B_3$, which applies its gate and listing and so differs between mechanisms. Levels of $\Delta_{\mathrm{coord}}$ are therefore not comparable across rows; Section~\ref{sec:experiments} compares only $M_{\mathrm{dep}}$, $\mathcal{M}_0$ and $\mathcal{M}_1$, which share both.
$\|$: maximizes reported value ($\mathcal{M}_2$) or stability ($\mathcal{M}_3$), not area, so within-round losses can occur.
``trunc.'': list-truncation loss only.
$\dagger$: partial, with pre-bundling; see text.
$\P$: per round (Def.~\ref{def:roundDSIC}); dynamic reporting across rounds is not covered
(Remark~\ref{rem:dynamic}).
$\S$: allocation unaffected outside near-ties of width $(1-\lambda')/\lambda'$; revenue-side only.
\end{table}

% ============================================================
% APPENDIX B ADDITION: the Groves payment display moved from Def. M2.
% Place it just before the proof of prop:m2, which references it.
% ------------------------------------------------------------
% The Clarke-pivot payments of Definition~\ref{def:m2} are
% \begin{equation}\label{eq:groves}
%   p_j = \Big[ \max_x \textstyle\sum_{k \neq j} \hat v_k(x) + \mu Q(x) \Big]
%       - \Big[ \textstyle\sum_{k \neq j} \hat v_k\big(f(\hat v)\big)
%         + \mu Q\big(f(\hat v)\big) \Big].
% \end{equation}
% ============================================================
\section{Experimental Evaluation}
\label{sec:experiments}
% =====================================================================
% Section 6: Experiments.  EDITED MAIN-PAPER VERSION.
% Numbers are from tableA_headline.csv and tableA2_paired.csv, 30 instances.
% ---------------------------------------------------------------------
% Changes vs exp_main_short.tex:
%  - "Design" paragraph: EoI-selection rule stated (PLACEHOLDER - set to
%    your simulator's actual rule) and a pointer to the bidding models.
%  - Gate paragraph rewritten around Prop. gate-split and Cor. no-orphan:
%    the orphan area now enters as the upper bound of Prop (ii), the
%    tau=0.7 anomaly is explained by the equality condition failing, and
%    a TODO marks where measured Delta_orph/Delta_cap go once the B_1'
%    solves are run.
%  - lambda paragraph: pointer to the reserve appendix added.
%  - Appendix labels app:bidding / app:reserve are PLACEHOLDERS; rename
%    to your actual labels for C.3 and C.7.
% =====================================================================
% \section{Experiments}
% \label{sec:experiments}

The theory locates the losses; this section measures them. The numbers do
not describe Kerala; they show which gaps matter and that the mechanisms'
ordering holds across synthetic instances.

% The theory says where the deployed mechanism loses land and what each
% realignment should recover; this section asks how much. We do not claim
% these numbers describe Kerala, only that they show which gap is large
% enough to matter and that the ordering of the mechanisms survives variation across synthetic instances.
% (Appendix~\ref{app:limitations}).

\paragraph{Design.}
An instance has $300$ parcels and $50$ groups. Parcel areas are lognormal with median below
the listing floor, so most parcels are too small to list alone; groups come in two types
differing in score, skill and fixed cost; and total capacity is $0.75$ of listable area,
keeping the demand side scarce, as the field suggests. Both sides register over the horizon
under a decaying arrival process. Rounds are fortnightly over fifteen years and each group
files at most five EoIs per round (under $\mathcal{M}_3$, a preference list of that length),
on the listed plots with the highest per-acre value $V_{ij}$. Headline results take one-step
misreporting under the bid-based mechanisms, at $\lambda = 0.5$ and $\bar\tau = 0.5$;
truthful reporting, iterated best response and the $\lambda$ and $\bar\tau$ sweeps are
reported separately (Appendix~\ref{app:bidding}). We draw $30$ instances and run every
mechanism once on each; runs are deterministic given the instance, so all comparisons are
within-instance. Parameters are in Appendix~\ref{app:experiments}.

\begin{figure}[t]
    \centering
    \includegraphics[width=\linewidth]{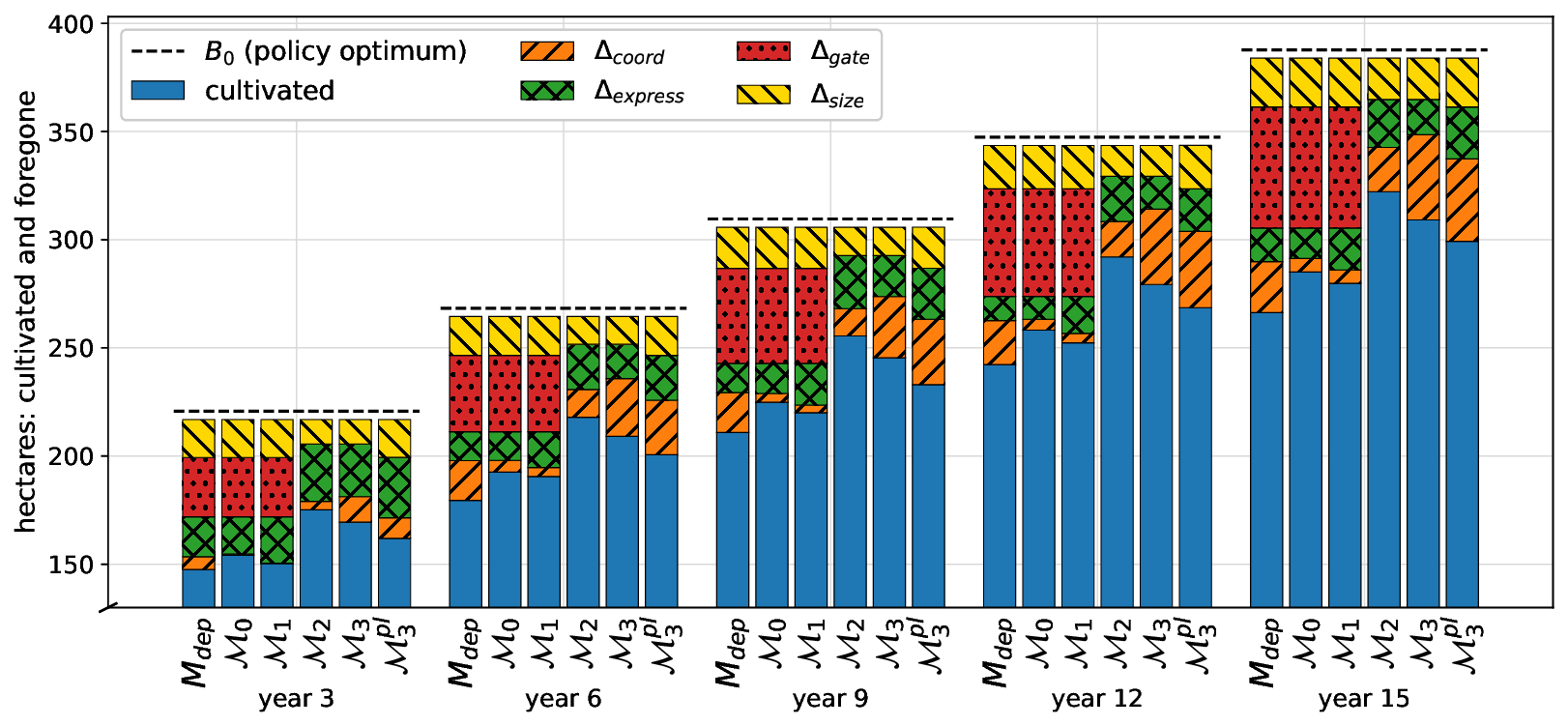}
    \Description{Stacked bar chart of hectares at years 3, 6, 9, 12 and 15 for six
mechanisms. Each bar splits land into cultivated area and the four gap terms;
the gate term is the largest gap for the deployed mechanism, M0 and M1, and is
absent for M2 and M3.}
    \caption{The decomposition at each checkpoint, as means over the $30$
instances (for $\mathcal{M}_2$, also over $\mu = 0$ and $\mu = 0.02$).
$\mathcal{M}_2$ and $\mathcal{M}_3$ use pre-bundling; $\mathcal{M}_3^{pl}$
is $\mathcal{M}_3$ without it. Each bar splits the land registered by that
year into land under cultivation and land forgone to each gap; bars sum to
$B_0$, the dashed line. The axis starts at $130$~ha, so the gap blocks are to scale, but the
cultivated block is shortened.}
    \label{fig:decomposition}
\end{figure}

\paragraph{The decomposition.}
Figure~\ref{fig:decomposition} reports the four terms at three-year
checkpoints. Their composition barely shifts, and the deployed mechanism's
gap to $B_0$ never closes. One term dominates: over the full horizon the
gate costs $56.0 \pm 10.0$~ha, against $22.6 \pm 4.6$ for the listing
floor, $23.6 \pm 4.2$ for coordination and $15.5 \pm 2.9$ for costly
expression (95\% intervals, Table~\ref{tab:decomp}). $\mathcal{M}_2$ and
$\mathcal{M}_3$ remove it outright; their pre-bundling cuts
$\Delta_{\mathrm{size}}$ only to $19.1$~ha, since isolated or incompatible
parcels cannot be bundled (Appendix~\ref{sec:bundling}).

Which route the gate's cost takes decides the remedy (Remark~\ref{rem:gate}):
orphaning yields only to a lower threshold, while withdrawn capacity can
also be restored by admitting gated groups under bonds. At our threshold
the orphan area, an upper bound on $\Delta_{\mathrm{orph}}$
(Proposition~\ref{prop:gate-split}), is $11.8$~ha, so
$\Delta_{\mathrm{cap}} \ge 44.2$ of the $56.0$: nearly four fifths of the
loss is withdrawn capacity, which a remedy short of abolishing screening
could recover. This holds at moderate thresholds; at $\bar\tau = 0.7$ the
orphan area ($219$~ha) exceeds the whole term ($216$) and the bound no
longer separates the routes (Table~\ref{tab:taubar}). Lowering the
threshold is the cheapest lever, lifting $M_{\mathrm{dep}}$ from $320.7$
to $357.9$~ha and $\mathcal{M}_0$ to $382.2$ at $\bar\tau = 0.4$, at the
price of whatever the gate screens against, chiefly default, which we do
not model. It is no substitute for redesign: $\mathcal{M}_2$
($\mu = 0.02$) and $\mathcal{M}_3$ still activate $433$ and $454$~ha.

% \begin{figure}
%     \centering
%     \includegraphics[width=0.7\linewidth]{experiments/images/fig1b_paired}
%     \caption{Within-instance difference in hectare-years against $M_{\mathrm{dep}}$, $95\%$ intervals
%     over $30$ instances.}
%     \label{fig:paired}
% \end{figure}

\begin{figure}
    \centering
    \includegraphics[width=\linewidth]{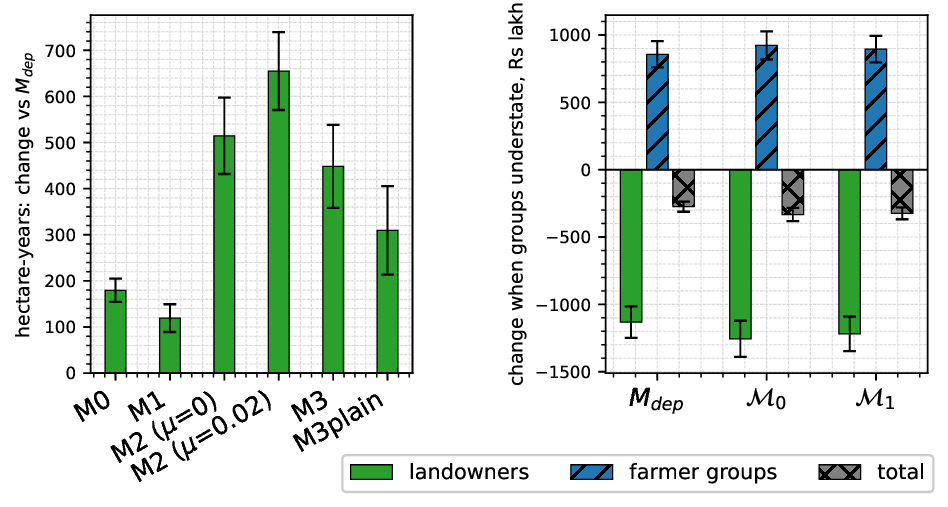}
    \Description{Left: bar chart of paired change in hectare-years against the deployed mechanism; all six mechanisms are positive, M2 at mu=0.02 highest. Right: bars showing landowners lose and farmer groups gain surplus under misreporting for the three bid-based mechanisms.}
    \caption{Left: Within-instance difference in hectare-years against $M_{\mathrm{dep}}$, $95\%$ intervals
    over $30$ instances. Right: Paired change in discounted surplus when groups understate the floor rather than
    report truthfully. $\mathcal{M}_2$ and $\mathcal{M}_3$ have no counterpart, taking a
    truthful valuation and no bid respectively. %Figure~\ref{fig:surplus-split} gives the full division by mechanism.
    }
    \label{fig:surplus}
\end{figure}

\paragraph{The strongest realignment is worth nearly a quarter of the deployed mechanism's output.}
Figure~\ref{fig:surplus} differences each mechanism against $M_{\mathrm{dep}}$ within
instance. All six improve on it and no interval touches zero. Production-weighted VCG gains
$+655$ hectare-years $[570, 739]$, $23\%$ over the deployed mechanism's $2838$;
transfer-free deferred acceptance gains $+448$ despite awarding each group at most one item
per round; and $\mathcal{M}_0$ gains $+180$, better on all $30$ instances, while changing
no rule at all (intervals in Table~\ref{tab:paired}). The ordering follows the diagnosis:
$\mathcal{M}_0$, a computation-only change, closes coordination alone, while
$\mathcal{M}_2$ and $\mathcal{M}_3$ also remove the gate, the largest term, at the cost of
payments or formula rents. Tonnes tell the same story (VCG $+6771$ on $28{,}559$), and
under VCG the smallholder share of activated area rises from $0.19$ to $0.31$. No mechanism
wins on everything, though: $\mathcal{M}_0$ pays landowners $20.7$~lakh less
$[-34.7, -6.8]$, trading contested-plot revenue for activated area as
Section~\ref{sec:m0} anticipates, while $\mathcal{M}_1$ through $\mathcal{M}_3$ raise it by
$36$ to $51$~lakh, a formula floor or reserve being harder to collapse where competition is
thin.

\paragraph{Misreporting transfers surplus from landowners to groups.}
Against truthful reporting, the one-step deviation of Theorem~\ref{thm:shading} costs
landowners $1132$~lakh, of which groups capture $857$; the remaining $275$ reflects
timing, longer contracts pushing surplus into discounted years, not lost output. It is also
Theorem~\ref{thm:duration}'s sharpest evidence. Truthful reporting drives floors up and
tenure down to $1.06$ years, against $4.73$ under misreporting. It lets more land, $341$
against $321$~ha, but contracts end within a year and are re-let, so hectare-years are
nearly equal ($2833$ against $2838$): a static activation count, favouring truthful
reporting, misses the tenure loss.

\paragraph{The score weight has limited effect on landowner revenue.}
Theorem~\ref{thm:shading}'s channel is real but small: raising $\lambda$ from $0.3$ to $0.7$
cuts landowner revenue from $82.5$ to $39.7$~lakh, yet it works by changing who wins, not
how much anyone shades (mean understatement rises only from $0.164$ to $0.168$), and the
bidding model moves the same transfer nineteen-fold, $1195$ against $63.5$. The reason is
thin competition: $82\%$ of awards draw a single EoI, and an uncontested plot is won at a
minimal bid whatever $\lambda$ is. With costlier EoIs or scarcer demand this persists; with
more applications per plot, $\lambda$ would matter more. Where competition is thin, tuning
$\lambda$ cannot protect landowners, and a planner should set rent directly, as
$\mathcal{M}_1$ through $\mathcal{M}_3$ do (Appendix~\ref{app:phi}).

\begin{figure}[t]
    \centering
    \includegraphics[width=\linewidth]{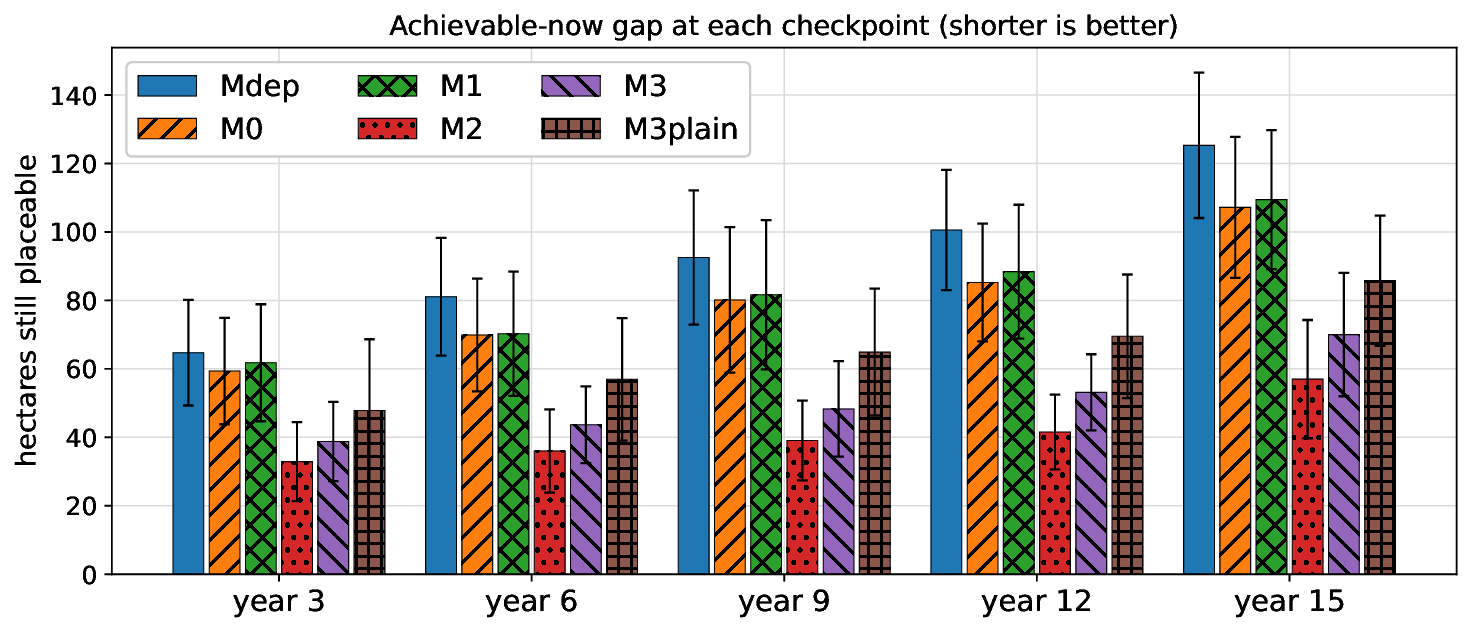}
    \Description{Grouped bar chart of hectares still placeable at five checkpoints; M2 lowest and the deployed mechanism highest at every checkpoint.}
    \caption{Hectares still placeable from each mechanism's own position, using its remaining
    capacity but none of its restrictions. This benchmark is common to all six, unlike
    $\Delta_{\mathrm{coord}}$, so the bars are comparable. Whiskers are one sd.}
    \label{fig:regret}
\end{figure}

\paragraph{Comparing across the full set.}
Since $B_3$ applies each mechanism's own restrictions, $\Delta_{\mathrm{coord}}$ can be read
only within a common gate and listing rule. Among the three that share both, the
coordination loss is nearly all recoverable by computation alone: $\mathcal{M}_0$ and
$\mathcal{M}_1$ cut it from $M_{\mathrm{dep}}$'s $23.6$ to $6.2$~ha, $\mathcal{M}_0$ better
on all $30$ instances, as Proposition~\ref{prop:m0} predicts. The $6.2$~ha they leave is the
cadence residual of Remark~\ref{rem:cadence}, which only pooling demand across rounds would
close. Nor does the overall ranking depend on each mechanism's own benchmark: a
mechanism-neutral one (Appendix~\ref{app:regret}) ranks the
mechanisms the same way at every checkpoint, $\mathcal{M}_2$ (averaged over $\mu$) leaving
least on the table and $M_{\mathrm{dep}}$ most (Figure~\ref{fig:regret}).

\paragraph{What the experiments do not test.}
Slow-establishing crops (mango, coconut) are never chosen: operating cost is proportional
to peak revenue and paid from year one, so such a crop meets mature-scale costs on
establishment-phase revenue. Tenure is therefore set by early-yielding crops, flat at
$4.5$ to $4.9$ years across all seven mechanisms, and Theorem~\ref{thm:duration} shows up
in the floor's effect on exit within a term, not in substitution between crops. The
duration channel separates bidding models, not designs.
\section{Discussion}
\label{sec:discussion}

\paragraph{Equity.}
Symmetric screening steers desirable plots toward well-resourced FPOs rather than SHG and
Kudumbashree units. A two-round reserve, giving a priority group first access to a subset
$R_1$ and allocating $R_2 = I^+ \setminus R_1$ competitively on the remaining capacity
$D'$, makes this tradeoff explicit: its cost
$\Delta_{\mathrm{eq}} = \mathrm{NW}^*(I^+; D) - \mathrm{NW}^*(R_1; D) - \mathrm{NW}^*(R_2; D')
\ge 0$ can be priced under $\mathcal{M}_3$ in tonnes as well as
hectares~\cite{hafalir2013effective}.

The decomposition needs only an objective expressible as an optimum over allocations and
restrictions that nest, so it extends to housing lotteries, procurement, and spectrum or
grazing-rights allocation; what varies is which term dominates. Appendix~\ref{app:ethics}
covers sources, dual use and limitations.

\section{Conclusion}
\label{sec:conclusion}
Knowing that a deployed mechanism misses its objective helps a planner little unless the
loss can be located. Our ladder of nested relaxations attributes it to design decisions: on
NAWO-DHAN, to four terms, one of which alone precludes any finite approximation guarantee,
compounded by two incentive channels a static activation count misses. Because each
realignment closes an identified term, a computation-only fix and a transfer-free redesign
can be compared on a common scale. The mechanisms are standard; the decomposition guides
which to adopt.

%%%%%%%%%%%%%%%%%%%%%%%%%%%%%%%%%%%%%%%%%%%%%%%%%%%%%%%%%%%%%%%%%%%%%%%%

%%% The acknowledgments section is defined using the "acks" environment
%%% (rather than an unnumbered section). The use of this environment 
%%% ensures the proper identification of the section in the article 
%%% metadata as well as the consistent spelling of the heading.

\begin{acks}
If you wish to include any acknowledgments in your paper (e.g., to 
people or funding agencies), please do so using the `\texttt{acks}' 
environment. Note that the text of your acknowledgments will be omitted
if you compile your document with the `\texttt{anonymous}' option.
\end{acks}

%%%%%%%%%%%%%%%%%%%%%%%%%%%%%%%%%%%%%%%%%%%%%%%%%%%%%%%%%%%%%%%%%%%%%%%%

%%% The next two lines define, first, the bibliography style to be 
%%% applied, and, second, the bibliography file to be used.

\bibliographystyle{ACM-Reference-Format} 
\bibliography{ref}

%%%%%%%%%%%%%%%%%%%%%%%%%%%%%%%%%%%%%%%%%%%%%%%%%%%%%%%%%%%%%%%%%%%%%%%%

% \input{shorter_Version/appendix_short}
% ============================================================
% REBUILT APPENDIX (replaces appendix_short.tex)
% ------------------------------------------------------------
% Changes:
%  - App. A made self-contained: restates the logistic revenue form
%    (eq:revenue-app) and the exit rule, since old main-text eqs.
%    (1)-(3) no longer exist; the closed form now lives HERE under
%    its original label eq:Tstar_closed (Theorem thm:duration's
%    statement references it).
%  - App. B reordered to follow the main text: Sec. 4 results first
%    (prop:conditional, thm:gate, prop:gate-split, cor:no-orphan,
%    prop:coord, thm:shading, thm:duration), then Sec. 5
%    (prop:m0, lem:nearties, prop:m2, prop:m3).
%  - NEW: full proof of thm:gate (previously only a main-text proof
%    idea pointing at an appendix proof that did not exist).
%  - NEW: proofs of prop:gate-split and cor:no-orphan.
%  - MOVED IN: proofs of thm:shading (verbatim) and thm:duration
%    (expanded from the proof idea), and the Groves display
%    eq:groves, placed before the proof of prop:m2 which cites it.
%  - FIXES: prop:m0 proof now says {1 -> P_1, 2 -> P_2} (was A, B);
%    prop:coord proof cites Definition~\ref{def:mdep} (was "Definition 1").
% Restatements match the CONDENSED main-text wording.
% ============================================================

\appendix

\section{Revenue Form and the Exit Year}
\label{app:exit}

Per-acre gross revenue is the logistic specialization of the sigmoid of crop
growth~\citep{yin2003flexible},
\begin{equation}
 R_{ij}^c(t) = \frac{R_{ij}^{c,\max}}{1 + e^{-\rho_c(t - t^{*,c})}},
 \qquad R_{ij}^{c,\max} = q_i \theta_j \bar{R}^c,
 \label{eq:revenue-app}
\end{equation}
with growth rate $\rho_c$ and inflection year $t^{*,c}$; annual crops are the
limit $\rho_c \to \infty$, $t^{*,c} \approx 0$, giving constant revenue from
year~$0$. With the escalating floor and private cost of
Section~\ref{sec:model}, surplus is
$\pi^c_{ij}(t) = R^c_{ij}(t) - G_0(1+g)^t - \kappa_{ij}$, and the exit year
$T^{*,c}$ is the last $t \in [0, T_c-1]$ with $\pi^c_{ij}(t) \ge \bar\pi_j$,
$T^{*,c} = \varnothing$ if no year qualifies.

With revenue constant in $t$, the exit condition $\pi^c_{ij}(T^*) = \bar\pi_j$
reads
\begin{equation}
 R_{ij}^c - G_0(1+g)^{T^*} - \kappa_{ij} = \bar{\pi}_j .
\end{equation}
With $N_{ij}^c \equiv R_{ij}^c - \kappa_{ij} - \bar{\pi}_j$ this is
$N_{ij}^c = G_0(1+g)^{T^*}$. Dividing by $G_0 > 0$ and taking logarithms,
\begin{equation}
 \ln\!\left(\frac{N_{ij}^c}{G_0}\right) = T^* \ln(1+g),
\end{equation}
and imposing the horizon cap $T^{*,c} \le T_c - 1$ gives
\begin{equation}
 T^{*,c} = \min\left\{ T_c - 1,\ \left\lfloor
 \frac{\ln(N^c_{ij}/G_0)}{\ln(1+g)} \right\rfloor \right\},
 \qquad 0 < G_0 \le N^c_{ij}.
 \label{eq:Tstar_closed}
\end{equation}
A higher $\bar\pi_j$ lowers $N^c_{ij}$ and hence $T^{*,c}$: the agent exits
earlier when it insists on a larger margin.

The three regimes follow by comparing $G_0$ to the two endpoints. For
$G_0 \le N^c_{ij}(1+g)^{-(T_c-1)}$ the bracketed expression is at least
$T_c - 1$, so the cap binds and the contract runs its natural term. For
$N^c_{ij}(1+g)^{-(T_c-1)} < G_0 \le N^c_{ij}$ the interior expression
applies. For $G_0 > N^c_{ij}$ the logarithm is negative, so even year zero
fails the threshold and $T^{*,c} = \varnothing$: the crop is not viable at
floor $G_0$.

The boundary case $G_0 = 0$ is not covered by~\eqref{eq:Tstar_closed}, which
requires $G_0 > 0$. There the surplus $R^c_{ij}(t) - \kappa_{ij}$ is
non-decreasing in $t$, so if any year clears the threshold every later year
does, and the exit rule returns $T^{*,c} = T_c - 1$.

\section{Omitted Proofs}
\label{app:proofs}

\par\addvspace{\medskipamount}\noindent\textbf{Proposition~\ref{prop:conditional} (restated).}\ \emph{In any round $r$, every plot $i \in L_r$ with at least one admissible EoI in $\mathcal{E}_r$ is allocated by $M_{\mathrm{dep}}$, provided that each agent's remaining capacity at the start of the round is at least the total area of the plots on which it holds the highest composite score.}
\par\addvspace{\medskipamount}

\begin{proof}
Fix a round $r$ and process its plots in the mechanism's order. We show by
induction that each plot $i \in L_r$ with at least one admissible EoI goes to
its highest-scoring agent $j^*(i) = \arg\max_{j:(i,j)\in\mathcal{E}_r}
\Phi_{ij}$, which is well defined since that set is finite and nonempty.
Suppose this holds for every plot processed before $i$. Then the plots
already awarded to $j^*(i)$ in this round are plots on which it holds the
highest composite score, and so is $i$. By hypothesis $j^*(i)$'s remaining
capacity at the start of the round covers the total area of all such plots,
so after its earlier awards it still has capacity for $a_i$, is not skipped,
and plot $i$ is allocated. Hence every plot in $L_r$ with an admissible EoI
is allocated in round $r$.
\end{proof}

\par\addvspace{\medskipamount}\noindent\textbf{Theorem~\ref{thm:gate} (restated).}\ \emph{Let
$O = \{\, i \in I^+ : a_i \ge \underline{a},\ \max_{j \in F_i} \tau_j < \bar\tau \,\}$ be the
listable, feasible plots whose every revenue-feasible agent is excluded by the threshold.
Then (i) $\Delta_{\mathrm{gate}} \ge \sum_{i \in O} a_i$ whenever the gated agents'
capacities jointly accommodate $O$; and (ii) for every $k \in \mathbb{N}$ there is an
instance with $\mathrm{OPT_{NW}} = k\underline{a}$ on which $\mathrm{NW}(M_{\mathrm{dep}}) = 0$,
so the infimum of $\mathrm{NW}(M_{\mathrm{dep}};\mathcal{I})/\mathrm{OPT_{NW}}(\mathcal{I})$
over instances with $\mathrm{OPT_{NW}}(\mathcal{I}) > 0$ is zero. Since the exclusion
occurs at Stage~1, before any bid is submitted, no choice of $\lambda$, tie-breaking rule,
or bidding behavior recovers a bounded ratio.}
\par\addvspace{\medskipamount}

\begin{proof}
(i) Fix an optimal $B_2$ solution $x^\ast$. $B_2$ admits only agents with
$\tau_j \ge \bar\tau$, so no gated agent carries an assignment under $x^\ast$, and every
gated agent's capacity is wholly unused. By hypothesis the gated agents' capacities
jointly accommodate $O$: there is an assignment of each $i \in O$ to some agent in
$F_i$ (nonempty since $O \subseteq I^+$, and contained in the gated set by definition
of $O$) respecting those capacities. Adding it to $x^\ast$ is $B_1$-feasible --- the
plots of $O$ are listable and previously unassigned, the pairs are feasible, and no
capacity constraint binds --- and raises the activated area by $\sum_{i\in O} a_i$.
Hence $B_1 \ge B_2 + \sum_{i\in O} a_i$, i.e.\
$\Delta_{\mathrm{gate}} \ge \sum_{i\in O} a_i$.

(ii) Take $k$ plots of area $\underline{a}$ and $k$ agents, agent $j$ revenue-feasible for
plot $j$ alone, with $\tau_j < \bar\tau$ and capacity $\underline{a}$; there are no other
agents. Every $F_i$ is nonempty, so all $k$ plots lie in $I^+$ and
$\mathrm{OPT_{NW}} = k\underline{a}$, attained by the diagonal assignment. Stage~1 removes
every agent before any bid is submitted, so in every round $\mathcal{E}_r = \emptyset$
and nothing is ever allocated: $\mathrm{NW}(M_{\mathrm{dep}}) = 0$ for every
$\lambda$, every tie-breaking rule and every bidding behavior. Letting
$k \to \infty$ (or noting the ratio is already $0$ at any $k$) gives the infimum.
\end{proof}

\par\addvspace{\medskipamount}\noindent\textbf{Proposition~\ref{prop:gate-split} (restated).}\ \emph{Let
$\mathcal{G} = \{j : \tau_j < \bar\tau\}$, $\mathcal{S} = F \setminus \mathcal{G}$, and let $B_{1'}$ be the $B_1$
program on the listable plots minus $O$, with all agents admitted. With
$\Delta_{\mathrm{orph}} := B_1 - B_{1'}$ and $\Delta_{\mathrm{cap}} := B_{1'} - B_2$:
(i) $\Delta_{\mathrm{gate}} = \Delta_{\mathrm{orph}} + \Delta_{\mathrm{cap}}$, both
nonnegative; (ii) $\Delta_{\mathrm{orph}} \le \sum_{i\in O} a_i$, with equality when the
gated agents' capacities accommodate $O$ jointly with their assignments in some optimal
$B_{1'}$ solution; (iii) $\max\{0,\, B_{1'} - \sum_{j\in \mathcal{S}} D_j\} \le
\Delta_{\mathrm{cap}} \le \sum_{j\in \mathcal{G}} D_j$.}
\par\addvspace{\medskipamount}

\begin{proof}
\emph{(i)} Setting $x_{ij}=z_i=0$ for $i\in O$ maps any $B_{1'}$-feasible solution to a
$B_1$-feasible one of equal value, so $B_1\ge B_{1'}$. Setting $x_{ij}=0$ for $j\in \mathcal{G}$
maps any $B_2$-feasible solution (which uses no plot of $O$, since $F_i\subseteq \mathcal{G}$
there) to a $B_{1'}$-feasible one, so $B_{1'}\ge B_2$. Both differences are therefore
nonnegative and sum to $B_1-B_2=\Delta_{\mathrm{gate}}$ by definition.

\emph{(ii) Upper bound.} Fix an optimal $B_1$ solution and delete every assignment to a
plot in $O$. The result is $B_{1'}$-feasible and loses at most $\sum_{i\in O} a_i$, so
$B_{1'} \ge B_1 - \sum_{i\in O} a_i$.

\emph{(ii) Equality.} Fix an optimal $B_{1'}$ solution $x^\ast$ satisfying the
hypothesis: the gated agents' capacities net of their assignments under $x^\ast$ jointly
accommodate $O$. Augment $x^\ast$ by assigning each $i\in O$ to a feasible gated agent
within that remaining capacity; every $i\in O$ has $F_i\neq\emptyset$ and
$F_i\subseteq \mathcal{G}$, so such an agent exists and the augmentation is $B_1$-feasible. Hence
$B_1 \ge B_{1'} + \sum_{i\in O} a_i$, and with the upper bound, equality. Note the
hypothesis must reference capacity \emph{remaining after} an optimal $B_{1'}$
assignment: the weaker condition of Theorem~\ref{thm:gate}(i), which augments a $B_2$
solution, lower-bounds the sum $\Delta_{\mathrm{orph}}+\Delta_{\mathrm{cap}}$ but cannot
apportion it.

\emph{(iii) Upper bound.} Fix an optimal $B_{1'}$ solution and delete every assignment
to an agent in $\mathcal{G}$. The result is $B_2$-feasible, and the deleted area is at most
$\sum_{j\in \mathcal{G}} D_j$ by the capacity constraints, so $B_2 \ge B_{1'} - \sum_{j\in \mathcal{G}} D_j$.
\emph{Lower bound.} Any $B_2$-feasible solution activates at most $\sum_{j\in \mathcal{S}} D_j$,
again by the capacity constraints; hence
$\Delta_{\mathrm{cap}} = B_{1'}-B_2 \ge B_{1'} - \sum_{j\in \mathcal{S}} D_j$, and
$\Delta_{\mathrm{cap}}\ge 0$ by (i).
\end{proof}

\par\addvspace{\medskipamount}\noindent\textbf{Corollary~\ref{cor:no-orphan} (restated).}\ \emph{The infimum
of Theorem~\ref{thm:gate}(ii) is zero already over instances with $O = \emptyset$, with
no condition on the gated agents' capacities.}
\par\addvspace{\medskipamount}

\begin{proof}
Take $k$ plots of area $\underline{a}$, quality and feasibility such that all agents below are
revenue-feasible for the plots stated. Add one surviving agent $s$ with
$\tau_s\ge\bar\tau$, feasible for every plot, with capacity $D_s = \underline{a} - \varepsilon$
for any $\varepsilon\in(0,\underline{a})$; and $k$ gated agents, each with $\tau_j<\bar\tau$,
capacity $\underline{a}$, and feasible for exactly one plot. Every plot has $s\in F_i$, so
$O=\emptyset$. Assigning each plot its gated agent shows $B_1 = k\underline{a}$. Under the gate
only $s$ remains, and $D_s < \underline{a} \le a_i$ makes every assignment infeasible, so
$B_2 = 0$ and $\mathrm{NW}(M_{\mathrm{dep}})=0$ in every round regardless of bids,
tie-breaking, or $\lambda$. The instance is not a knife-edge in $\varepsilon$, and its
field analogue is the experiments' regime: eligible groups whose capacity is already
committed, with the residual demand for marginal plots sitting below the threshold.
\end{proof}

\par\addvspace{\medskipamount}\noindent\textbf{Proposition~\ref{prop:coord} (restated).}\ \emph{For every fixed processing order, there are rounds on which $M_{\mathrm{dep}}$ activates strictly less area than the optimal assignment over the same $\mathcal{E}_r$; in particular $\Delta_{\mathrm{coord}} > 0$ is possible with two plots and two agents.}
\par\addvspace{\medskipamount}

\begin{proof}
Name the round's plots so $P_2$ is processed first. Let $P_1$ and $P_2$ have equal
area, and let agents 1 and 2 have capacity for one plot each. Consider the
expressions of interest:
\[
  \mathcal{E}_r = \{(P_1,1), (P_2,1), (P_2,2)\}
\]
with $\Phi_{P_2 1} > \Phi_{P_2 2}$. Agent~1 expresses interest in both plots,
which Definition~\ref{def:mdep} permits. Processing $P_2$ first awards it to agent~1,
exhausting agent~1's capacity; when $P_1$ is processed, its only EoI fails the
capacity check and $P_1$ is stranded.
\end{proof}

\par\addvspace{\medskipamount}\noindent\textbf{Theorem~\ref{thm:shading} (restated).}\ \emph{Fix plot $i$ in
round $r$ and hold rivals' bids fixed. Agent $j$ wins iff
$\hat b_{ij} > \max_{k \neq j} \{ \hat b_{ik} - \tfrac{\lambda}{1-\lambda}(\tau_j -
\tau_k) \}$. Let $j'$ be the maximizing rival and $\Delta\tau = \tau_j - \tau_{j'}$. If
$\Delta\tau > 0$, agent $j$ wins with bids strictly below $\hat b_{ij'}$, understating
its bid by up to $\min\{\hat b_{ij'},\, \tfrac{\lambda}{1-\lambda}\Delta\tau\}$, and
winning at a bid of zero when $\tfrac{\lambda}{1-\lambda}\Delta\tau > \hat b_{ij'}$.}
\par\addvspace{\medskipamount}

\begin{proof}
Agent $j$ beats $k$ iff $\lambda\tau_j + (1-\lambda)\hat b_{ij} > \lambda\tau_k +
(1-\lambda)\hat b_{ik}$; dividing by $(1-\lambda) > 0$ and taking the maximum over $k$
gives the condition. When $\Delta\tau > 0$ the right-hand side falls strictly below
$\hat b_{ij'}$, and since bids are nonnegative the realized understatement is capped at
$\hat b_{ij'}$. The margin $\tfrac{\lambda}{1-\lambda}\Delta\tau$ is strictly increasing
in $\lambda$ and in $\Delta\tau$.
\end{proof}

\par\addvspace{\medskipamount}\noindent\textbf{Theorem~\ref{thm:duration} (restated).}\ \emph{Fix $(i,j)$ and crop $c$ with $T_c \ge 2$, and treat $T^{*,c}$ as real-valued.
Suppose the exit is interior, occurring before the crop's natural term ends,
so that $\pi^c_{ij}(T^{*,c}) = \bar\pi_j$ with $\dot\pi^c_{ij}(T^{*,c}) < 0$,
where $\dot\pi^c_{ij} = \partial \pi^c_{ij}/\partial t$. Then
\[
  \frac{\partial T^{*,c}}{\partial G_0}
  = \frac{(1+g)^{T^{*,c}}}{\dot\pi^c_{ij}(T^{*,c})} < 0,
  \qquad G_0 = b_{i j^*},
\]
so the winner's exit year strictly decreases in its own winning bid. Under constant revenue this equals $-1/(G_0\ln(1+g))$, the derivative
of $\ln(N^c_{ij}/G_0)/\ln(1+g)$ in~\eqref{eq:Tstar_closed}.}
\par\addvspace{\medskipamount}

\begin{proof}
Let $H(t, G_0) = \pi^c_{ij}(t) - \bar\pi_j$. At an interior exit,
$H(T^{*,c}, G_0) = 0$ with $\partial H/\partial t = \dot\pi^c_{ij}(T^{*,c}) < 0$ by the
exit rule, so the implicit function theorem applies and
\[
  \frac{\partial T^{*,c}}{\partial G_0}
  = -\frac{\partial H/\partial G_0}{\partial H/\partial t}
  = -\frac{-(1+g)^{T^{*,c}}}{\dot\pi^c_{ij}(T^{*,c})}
  = \frac{(1+g)^{T^{*,c}}}{\dot\pi^c_{ij}(T^{*,c})} < 0 .
\]
Once revenue has plateaued, $\dot\pi^c_{ij}(t) = -G_0(1+g)^t\ln(1+g)$, giving
$\partial T^{*,c}/\partial G_0 = -1/(G_0\ln(1+g))$, the derivative of the interior
expression in~\eqref{eq:Tstar_closed}.
\end{proof}

\par\addvspace{\medskipamount}\noindent\textbf{Proposition~\ref{prop:m0} (restated).}\ \emph{In every round, conditional on the capacities available at its start, $\mathcal{M}_0$
activates the maximum area achievable over $\mathcal{E}_r$; on a single-round instance $\Delta_{\mathrm{coord}} = 0$, and on the
instance of Proposition~\ref{prop:coord} $\mathcal{M}_0$ activates both plots.
Because no report is used differently, Theorems~\ref{thm:shading}
and~\ref{thm:coupling} persist verbatim.}
\par\addvspace{\medskipamount}

\begin{proof}
The first claim holds by construction: $\mathcal{M}_0$'s round-$r$ output is a maximizer of the displayed program, and on a single-round instance that program is exactly $B_3$. In the instance of Proposition~\ref{prop:coord}, the assignment $\{1 \mapsto P_1,\, 2 \mapsto P_2\}$ is feasible and activates both plots, so $\mathcal{M}_0$ selects an assignment of equal (maximal) area. The final claim holds because $\mathcal{M}_0$ changes no mapping from reports to outcomes that any agent faces at bidding time within a round.
\end{proof}

\par\addvspace{\medskipamount}\noindent\textbf{Lemma~\ref{lem:nearties} (restated).}\ \emph{Under~\eqref{eq:m1score}, agent $k$ outranks agent $j$ on plot $i$
($\Phi'_{ik} > \Phi'_{ij}$) while $\widehat Q_{ij} > \widehat Q_{ik}$
only if
\[
  \widehat Q_{ij} - \widehat Q_{ik} \;<\; \tfrac{1-\lambda'}{\lambda'}.
\]
Conversely, if the gap is at least $\tfrac{1-\lambda'}{\lambda'}$, no
pair of admissible bids reverses the ranking. As $\lambda' \to 1$ the
threshold vanishes.}
\par\addvspace{\medskipamount}

\begin{proof}
$\Phi'_{ik} > \Phi'_{ij}$ iff
$(1-\lambda')(\hat b_{ik} - \hat b_{ij}) >
\lambda'(\widehat Q_{ij} - \widehat Q_{ik})$. Since bids are normalized
to $[0,1]$, the left side is at most $1-\lambda'$, which gives the
inequality. If the gap is at least $\tfrac{1-\lambda'}{\lambda'}$, the
right side is at least $1-\lambda'$, so the inequality fails for every
bid pair.
\end{proof}

The Clarke-pivot payments of Definition~\ref{def:m2} are
\begin{equation}\label{eq:groves}
  p_j = \Big[ \max_x \textstyle\sum_{k \neq j} \hat v_k(x) + \mu Q(x) \Big]
      - \Big[ \textstyle\sum_{k \neq j} \hat v_k\big(f(\hat v)\big)
        + \mu Q\big(f(\hat v)\big) \Big].
\end{equation}

\par\addvspace{\medskipamount}\noindent\textbf{Proposition~\ref{prop:m2} (restated).}\ \emph{Suppose each agent expresses only bundles of nonnegative net reported
value and the rule assigns only expressed bundles. Then:
(i)~truthful reporting is weakly dominant for every agent, in the per-round sense of
Definition~\ref{def:roundDSIC};
(ii)~$p_j \ge 0$ for every $j$, so the mechanism runs no deficit;
(iii)~truthful participation is individually rational; and
(iv)~$B_1 = B_2$, hence $\Delta_{\mathrm{gate}} = 0$: the failure mode
of Theorem~\ref{thm:gate} cannot arise.}
\par\addvspace{\medskipamount}

\begin{proof}
Write $W(x) = \sum_k \hat v_k(x) + \mu Q(x)$ and
$W_{-j}(x) = W(x) - \hat v_j(x)$; note $Q$ is computed from verified
attributes, so no report moves it.
(i)~Fix $j$ and the other reports. Agent $j$'s utility is
$u_j = v_j(f(\hat v)) - p_j =
\big[ v_j(f(\hat v)) + W_{-j}(f(\hat v)) \big] - \max_x W_{-j}(x)$.
The subtracted term is independent of $\hat v_j$, and the bracket is
maximized when $f(\hat v)$ maximizes $v_j(\cdot) + W_{-j}(\cdot)$,
which~\eqref{eq:affine} delivers exactly under $\hat v_j = v_j$.
(ii)~By~\eqref{eq:groves}, $p_j = \max_x W_{-j}(x) -
W_{-j}(f(\hat v)) \ge 0$, since $f(\hat v)$ lies in the feasible set of
the maximization.
(iii)~Under truthful reporting, $u_j = W(f(\hat v)) - \max_x W_{-j}(x)$.
Let $x^{*}$ maximize $W_{-j}$. Since $f(\hat v)$ maximizes $W$,
$u_j \ge W(x^{*}) - W_{-j}(x^{*}) = \hat v_j(x^{*}) \ge 0$, the last
inequality by the nonnegativity hypothesis.
(iv)~With no gate, the agent pools defining $B_1$ and $B_2$ coincide.
\end{proof}

\par\addvspace{\medskipamount}\noindent\textbf{Proposition~\ref{prop:m3} (restated).}\ \emph{Within a round, the outcome of $\mathcal{M}_3$ is stable with respect to
the production priorities, and reporting the submitted list in true order
is dominant in the sense of Definition~\ref{def:roundDSIC}. The floor is
exogenous to reports, so Theorems~\ref{thm:shading}
and~\ref{thm:coupling} do not apply, and every plot in $I^+$ has a
nonempty priority list, closing the gap of Theorem~\ref{thm:gate} up to
capacities.}
\par\addvspace{\medskipamount}

\begin{proof}[Proof sketch]
Fix a round. By Definition~\ref{def:m3} the mechanism awards each agent at most one of the
round's items, so within the round every agent demands a single object and the preferences
deferred acceptance sees are unit demand, whatever $D^r_j$ happens to be. Priorities are the
fixed order induced by $Q_{ij}$, which no report moves. Stability, and dominance of truthful
reporting for the proposing side, are then the classical properties of agent-proposing
deferred acceptance under unit demand and strict
priorities~\citep{gale1962college, roth1990two}, and dominance is per-round in the sense of
Definition~\ref{def:roundDSIC} because the round payoff is what those properties range over.

The restriction is what makes this available. Capacity here is an area budget over parcels of
differing size, so allowing several awards per round would induce preferences that are not
substitutable, and both conclusions fail in general~\citep{roth1990two}. The remaining
claims do not depend on it: there are no bids, so Theorem~\ref{thm:shading} is vacuous;
$G_0 = \varphi(q_i)$ is exogenous to reports, so the coupling of
Theorem~\ref{thm:coupling} is severed and contracts run their crop-natural lengths; and
without the gate every $i \in I^+$ has the nonempty $F_i$ in its priority list, so exclusion
is never forced and residual unmatched plots are due to capacities only. Dominance is
asserted for the order of a submitted list only; truncation is a separate deviation, which
Section~\ref{sec:da} treats as a cost-driven choice rather than deriving.
\end{proof}

% \input{experiments/exp_appendix}
% =====================================================================
% Appendix: full experimental detail.  Companion to Section 6.
% Numbers are from the generated tables over 30 instances.
% ---------------------------------------------------------------------
% Changes vs exp_appendix.tex:
%  - Groups paragraph: remark reference now labeled (rem:gate).
%  - Benchmarks: commented measurement note for the B_1' solve
%    (Delta_orph / Delta_cap), to uncomment once the runs exist.
%  - Bidding models: \label{app:bidding} ADDED (exp_main points here).
%  - fig:shading: width=0.\textwidth (zero width!) -> \linewidth.
%  - Full results: "acre-years" -> "hectare-years"; gate-term-zero
%    paragraph notes both components vanish.
%  - Limitations: the two routes now cite prop:gate-split /
%    cor:no-orphan / rem:gate instead of describing them informally.
%  - Bottom: replacement caption for tableC_taubar (fixes the
%    duplicated fragment and cites the proposition) - paste into
%    experiments/tables/tableC_taubar.tex.
%  - NOTE: exp_main's \ref{app:reserve} placeholder should be changed
%    to \ref{app:phi}, the label this file actually uses.
% =====================================================================
\section{Experimental detail}
\label{app:experiments}

\subsection{Instance generator}

Each instance is drawn from a single seed, and the same seed produces the same parcels,
groups, arrival schedule and crop feasibilities in any process, so every mechanism faces
an identical instance. Within a run the mechanisms share one instance object outright.

\paragraph{Parcels.}
$300$ parcels. Area is lognormal with median $8$ acres against a listing floor
$\underline{a} = 10$ acres, so roughly $60\%$ of parcels are individually unlistable and
form the raw material for $\Delta_{\mathrm{size}}$. Quality $q_i \sim \mathrm{Beta}(4,2)$. Each crop
is agronomically feasible on a parcel independently with probability $0.6$. Parcels are
scattered uniformly in a $20 \times 20$~km square, which is between a large block panchayat
and a small taluk.

\paragraph{Groups.}
$50$ groups of two types. Large groups (FPOs) hold higher technical scores, higher skill
and higher fixed costs; small groups (SHG and Kudumbashree units) sit near the eligibility
threshold and have lower fixed costs, reflecting family labor. This is what makes marginal
parcels viable for them and not for others, and it is the mechanism behind both routes of
Remark~\ref{rem:gate}. Capacities are drawn from type-specific ranges and then
rescaled so that total capacity equals $0.75$ of listable area. The rescaling fixes the
level of scarcity while the draw fixes relative sizes.

\begin{figure}[t]
    \centering
    \includegraphics[width=\linewidth]{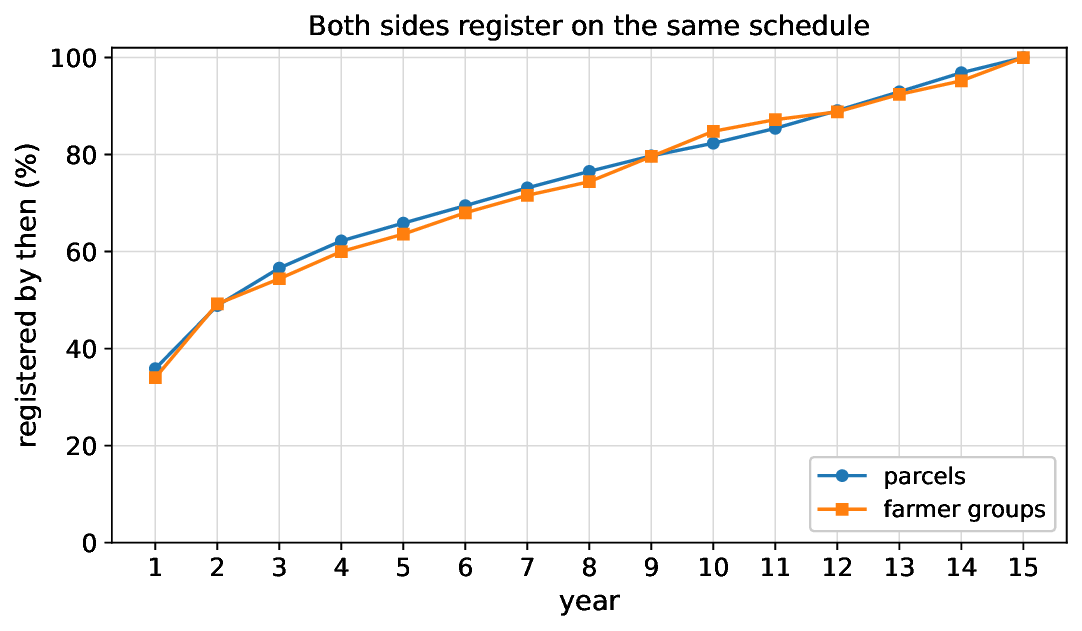}
    \Description{Line chart of cumulative share of parcels and farmer groups registered by year; both follow the same curve.}
    \caption{Both sides register on the same decaying schedule, so the ratio of arrived
    capacity to arrived land stays near $0.75$ throughout, not only at the horizon.}
    \label{fig:arrival-share}
\end{figure}

\begin{figure}[t]
    \centering
    \includegraphics[width=\linewidth]{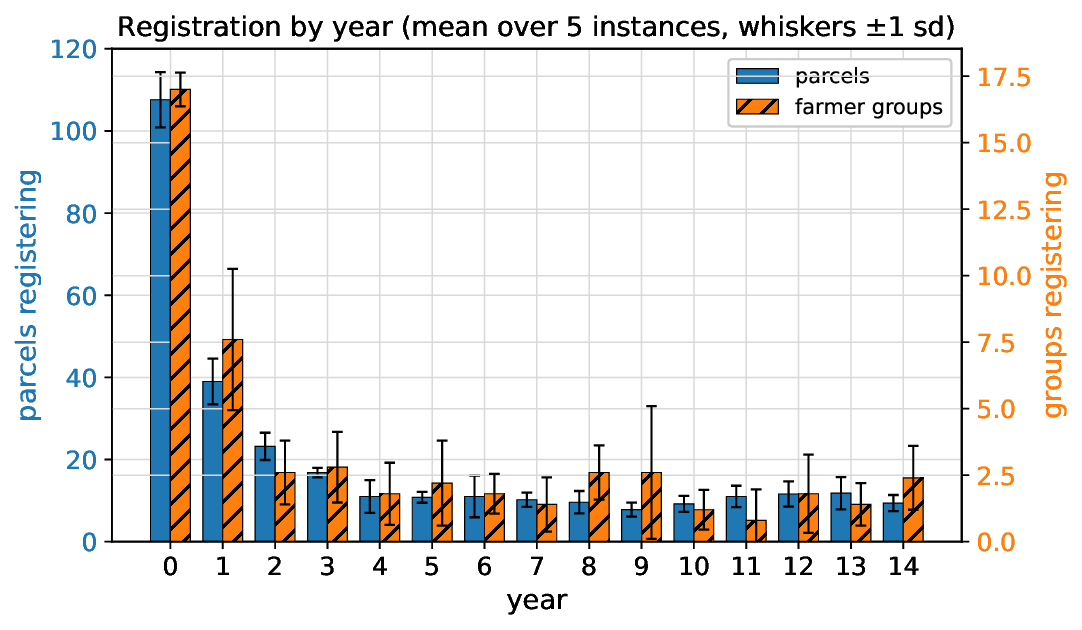}
    \Description{Bar chart of parcels and groups registering each year; roughly a third arrive in year one.}
    \caption{Registrations per year, parcels on the left axis and groups on the right. Roughly
    a third of each arrives in year one and the rest trickles in.}
    \label{fig:arrivals-count}
\end{figure}

\paragraph{Arrivals.}
Parcels and groups register under the same decaying process: half arrive uniformly across
the fifteen-year horizon and half from an exponential with a one-year time constant. About
a third of each is present by the end of year one
(Figures~\ref{fig:arrival-share} and~\ref{fig:arrivals-count}). Using the same shape for both keeps the
ratio of arrived capacity to arrived land close to $0.75$ throughout, rather than only at
the horizon. A group cannot bid before its own arrival round.

\paragraph{Mechanism parameters.}
$\mathcal{M}_1$ uses $\lambda' = 0.9$, so Lemma~\ref{lem:nearties}'s guarantee binds
outside near-ties of $\widehat Q$ narrower than $0.11$. The reserve is
$\varphi(q) = s\,q$ with $s$ at a quarter of the largest admissible slope
(Appendix~\ref{app:phi}). $\mathcal{M}_2$ is run at $\mu = 0$ and $\mu = 0.02$; the latter
prices a tonne of expected output at two percent of a surplus unit.

\paragraph{Cost.}
The round-level assignment of $\mathcal{M}_0$ and $\mathcal{M}_1$ is one integer program
per round. $\mathcal{M}_2$ is more expensive by a factor of the number of winners, since
each Groves payment needs the allocation recomputed without that agent; with a handful of
winners per round this is tens of programs per round rather than one.
$\mathcal{M}_3$ needs no solver at all. At our instance sizes every mechanism completes a
fifteen-year horizon in minutes on one core, but the comparison matters for a platform
sizing its own deployment: the cheapest repair computationally is also the cheapest
institutionally.

\paragraph{Contracts.}
Revenue for a perennial follows a logistic in years since planting; annuals are the fast
limit. Operating cost is a fixed fraction of a crop's peak revenue plus a type-specific
constant. A contract runs until the year in which operating profit falls below the group's
reservation level, which is the closed form derived in Appendix~\ref{app:exit}; the parcel
then returns to the pool and may be re-listed. The discount factor is $\delta = 0.85$,
an $18\%$ annual rate, which is what unsecured groups face from cooperative banks.

\subsection{Benchmarks}

All four benchmarks solve the same integer program over shrinking feasible regions, so
the four terms telescope exactly to $B_0$:
$B_0$ uses every arrived parcel and every arrived group; $B_1$ applies the listing rule the
mechanism actually uses, including its bundles; $B_2$ applies its eligibility gate, which
is empty for $\mathcal{M}_2$ and $\mathcal{M}_3$; $B_3$ restricts to the pairs for which an expression of
interest was actually filed. Benchmarks are recomputed at three-year checkpoints over
everything arrived by then, with the full original capacity, so a mechanism is measured
against what was achievable at that date rather than at the horizon.
% ---------------------------------------------------------------
% UNCOMMENT once the B_1' solves are run (measured gate split):
% The split of Proposition~\ref{prop:gate-split} adds one benchmark:
% $B_{1'}$ solves the $B_1$ program with the orphaned plots removed,
% one additional program per checkpoint, computed only for the
% mechanisms with a gate ($M_{\mathrm{dep}}$, $\mathcal{M}_0$, $\mathcal{M}_1$);
% for $\mathcal{M}_2$ and $\mathcal{M}_3$, $O = \emptyset$ and both
% components vanish by construction. Table~\ref{tab:decomp} reports
% $\Delta_{\mathrm{orph}}$ and $\Delta_{\mathrm{cap}}$ alongside
% $\Delta_{\mathrm{gate}}$; Table~\ref{tab:taubar}'s orphan column is
% $\sum_{i\in O} a_i$, the upper bound of
% Proposition~\ref{prop:gate-split}(ii), which is why it can exceed
% $\Delta_{\mathrm{gate}}$ at high thresholds.
% ---------------------------------------------------------------

The coordination term compares stock against stock: $B_3$ is the largest area that could be
under cultivation at once, so the mechanism's side of the comparison is hectares under
cultivation at that checkpoint, not hectares ever allocated. Cumulative allocation exceeds
any one-shot optimum once contracts end and capacity is reused, and comparing the two would
produce spurious negative gaps.

Because $B_3$ applies each mechanism's own gate and listing, $\Delta_{\mathrm{coord}}$ is
comparable only across mechanisms that share both. Tables~\ref{tab:decomp}
and~\ref{tab:paired} list it for every mechanism, since it is part of the decomposition and
a reader checking that the terms telescope needs all of them, but only the
$M_{\mathrm{dep}}$, $\mathcal{M}_0$, $\mathcal{M}_1$ rows may be read against one another: those three
share a gate and a listing rule, so their benchmarks coincide. The entries for
$\mathcal{M}_2$, $\mathcal{M}_3$ and $\mathcal{M}_3^{\mathrm{plain}}$ are gaps to higher
ceilings and are not comparable with them or with each other. For comparisons across the
full set we use the mechanism-neutral measure of Appendix~\ref{app:regret}.

\subsection{Bidding models}
\label{app:bidding}

For the three bid-taking mechanisms we report three behavioral assumptions.
\emph{Truthful} reporting has each group offer the largest floor at which the match remains
profitable; it is a benchmark rather than a prediction. \emph{Myopic misreporting} has each
group offer the least that beats its rivals, assuming those rivals report truthfully. This
is the one-step deviation of Theorem~\ref{thm:shading}, and it is the bid shading familiar
from first-price settings: a group understates what it could afford in order to keep the
difference. \emph{Iterated best response} repeats that
adjustment to convergence. The last two coincide exactly, not approximately: across all
three score weights, every reported outcome under iterated best response equals its myopic
counterpart to machine precision, so the process converges in one step and no group's
adjustment changes any other group's best reply. We report this rather than claim anything
about equilibrium existence, and Table~\ref{tab:bidding} therefore reports only the
two distinct behaviors.

\subsection{Pre-bundling}
\label{sec:bundling}
Under $\mathcal{M}_2$ and $\mathcal{M}_3$, sub-threshold parcels are
recovered by offering bundles. Candidates are generated every round from
the parcels listed in that round, so nothing is ever bundled with land
that has not yet registered. A candidate must satisfy three conditions:
every pair of its members lies within $2$~km, which models a group working
the pieces as one unit rather than merely reaching each from some
reference parcel; the members share at least one feasible crop; and the
total area fits the largest remaining capacity among the groups able to
bid that round, since a bundle nobody present could farm is not worth
offering. Bundles anchored on a listed parcel and bundles formed from
sub-threshold parcels alone are both generated; the latter outnumber the
former by roughly three to one, and omitting them would discard most of
the recoverable area.

Enumeration is capped at four sub-threshold parcels per bundle and five
candidates per anchor. When more candidates are valid than the cap allows,
they are sampled rather than truncated in enumeration order, so no parcel
is favored by having a low index. Because of this cap, our reported
activation may understate what unrestricted combinatorial bundling could
achieve.

$\mathcal{M}_2$ receives the overlapping candidate set together with a
constraint admitting each base parcel at most once per round, which its
integer program absorbs as one additional row per parcel. Deferred
acceptance requires independent objects, so $\mathcal{M}_3$ instead
receives a disjoint listing, rebuilt each round by shuffling the
candidates and greedily accepting any whose parcels remain free. That
procedure is uniform over orderings rather than over disjoint sets, and we
claim no more.

Bundling does more for $\mathcal{M}_3$ than for $\mathcal{M}_2$. By
Definition~\ref{def:m3} a group receives at most one item per round, which
is what keeps the round's preferences unit demand and with them the
guarantees of Proposition~\ref{prop:m3}; the price is that a group commits
its capacity one item at a time. A composite counts as a single item, so
bundling lets a group commit more capacity per acceptance without
disturbing either guarantee. We therefore report
$\mathcal{M}_3^{\mathrm{plain}}$, the same mechanism with bundling
switched off, which isolates that effect: the difference between the two
is not only sub-threshold land recovered, but the throughput the one-item
rule would otherwise cost. $M_{\mathrm{dep}}$, the faithful deployed
baseline, never bundles; nor do $\mathcal{M}_0$ and $\mathcal{M}_1$, which
keep its listing rule so that their $\Delta_{\mathrm{coord}}$ is
comparable with it.

\subsection{Statistics}

Thirty instances. Every mechanism comparison is within-instance: we subtract the deployed
mechanism's value on the same seed before averaging. This matters more than the seed count,
because instance variation is common to both mechanisms and cancels in the difference. In
our runs the standard deviation of a raw level is an order of magnitude larger than that of
the corresponding paired difference, so a paired interval at thirty instances is tighter
than an unpaired one at several times that number. Intervals are $95\%$ Student-$t$ on the
paired differences. Time-series figures band one standard deviation across instances, which
answers a different question and is labeled as such.

% \subsection{Supporting figures}

\begin{figure}[t]
    \centering
    \includegraphics[width=\linewidth]{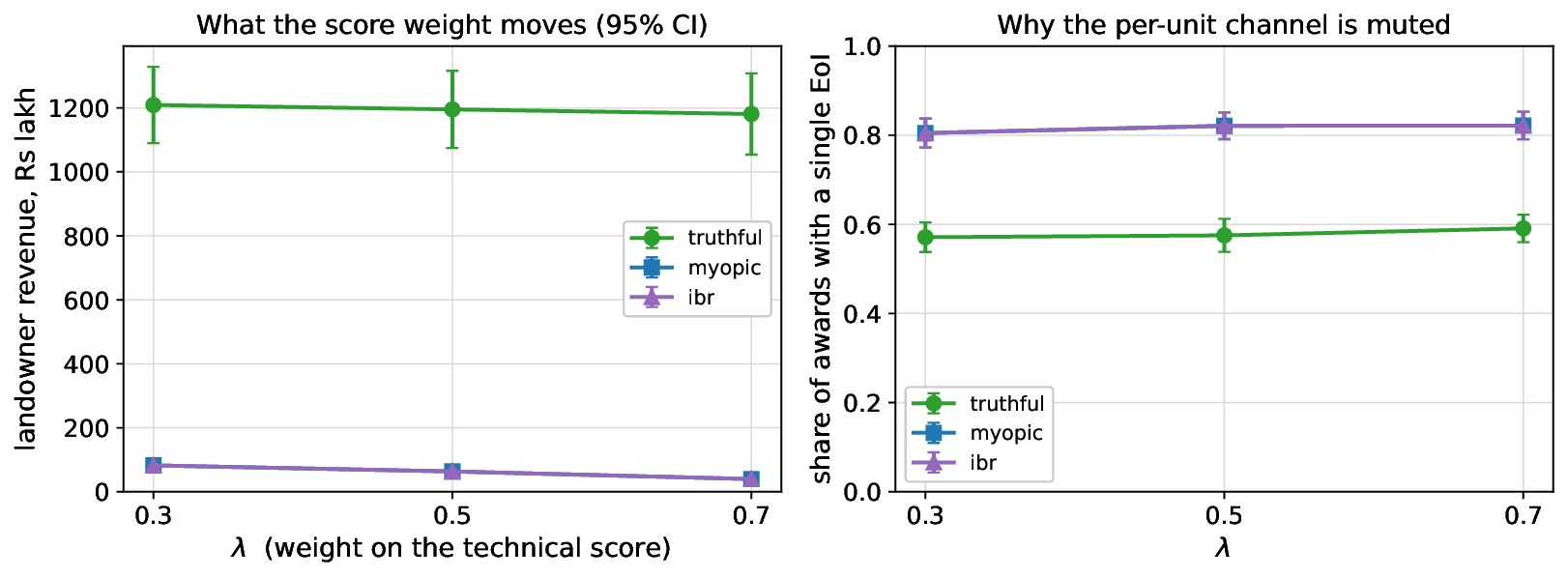}
    \Description{Left: landowner revenue against the score weight under three bidding models. Right: share of awards drawing a single expression of interest, around 0.8.}
    \caption{Left: landowner revenue against the score weight $\lambda$, under the three
    bidding models; the weight halves revenue under misreporting. Right: the share of awards
    drawing a single expression of interest, which is why the per-unit channel is muted.}
    \label{fig:shading}
\end{figure}

\begin{figure}[t]
    \centering
    \includegraphics[width=\linewidth]{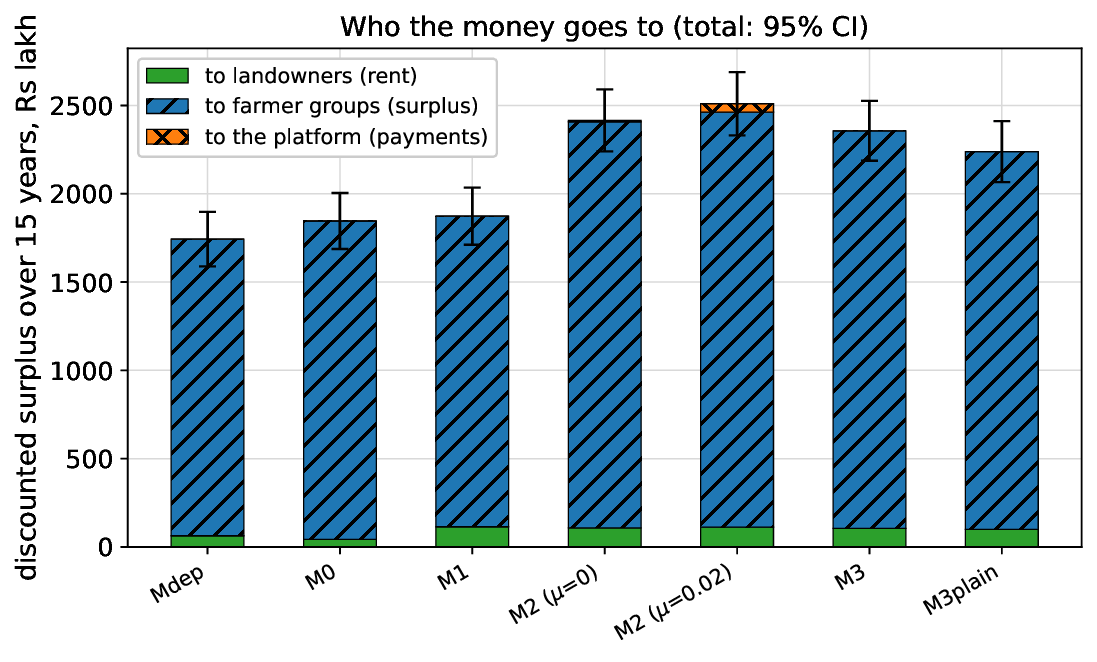}
    \Description{Stacked bars dividing discounted surplus among landowners, farmer groups and the platform for each mechanism.}
    \caption{How discounted surplus divides between landowners, farmer groups and the
    platform. Bar height is the total, and the interval is on it. Only $\mathcal{M}_2$
    generates platform revenue, the Groves payment.}
    \label{fig:surplus-split}
\end{figure}

\begin{figure}[t]
    \centering
    \includegraphics[width=\linewidth]{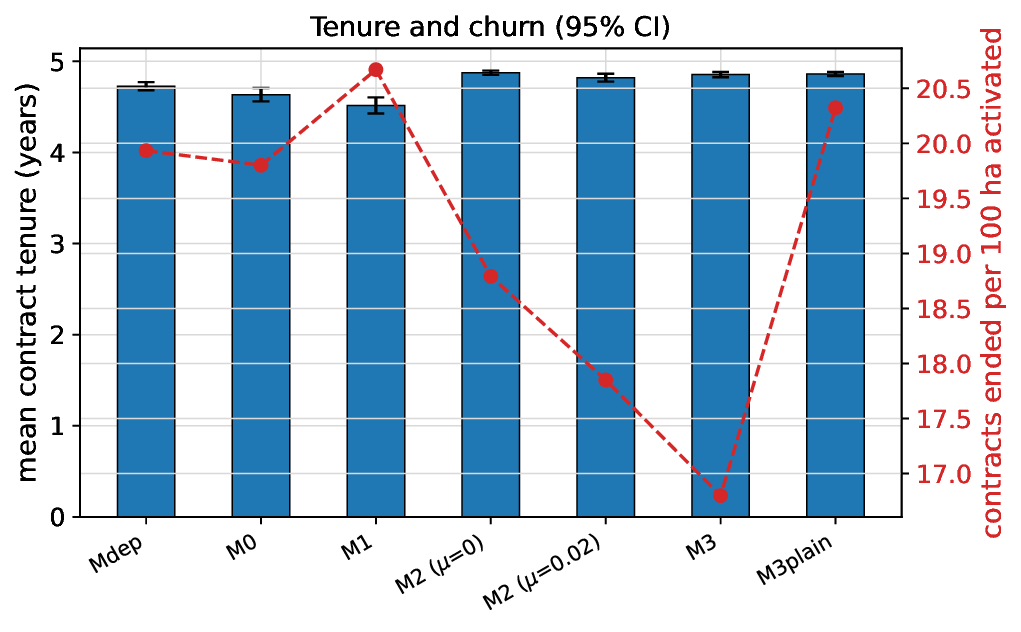}
    \Description{Bars of mean contract tenure, flat at about 4.5 to 4.9 years across mechanisms, with contracts ended per 100 hectares on a second axis.}
    \caption{Mean contract tenure, with contracts ended per $100$~ha activated on the right
    axis, normalized so a mechanism allocating more land does not appear to churn more.
    Tenure is flat across designs.}
    \label{fig:tenure}
\end{figure}

\begin{figure}[t]
    \centering
    \includegraphics[width=\linewidth]{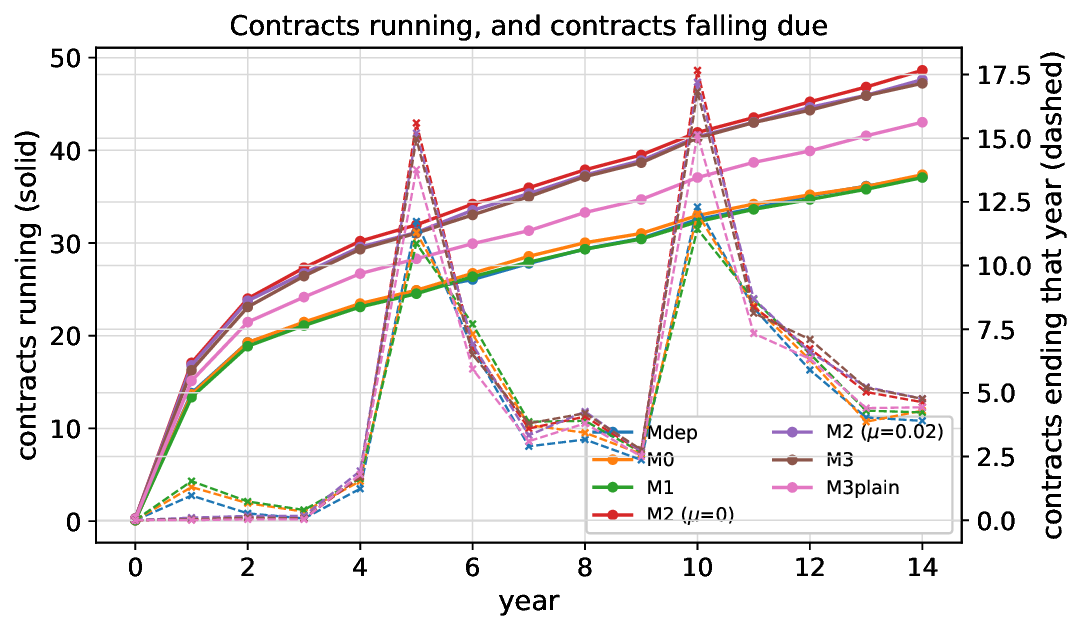}
    \Description{Lines of contracts running each year and contracts ending, with peaks at years five and ten.}
    \caption{Contracts running each year, with those falling due on the right axis; the area
    they cover is in Figure~\ref{fig:decomposition}. The peaks at years five and ten are
    cohort effects: parcels let in the opening rounds reach term together.}
    \label{fig:active}
\end{figure}

% \begin{figure}[t]
%     \centering
%     \includegraphics[width=\linewidth]{experiments/images/fig6_regret}
%     \caption{Hectares still placeable from each mechanism's own position, using its remaining
%     capacity but none of its restrictions. This benchmark is common to all six, unlike
%     $\Delta_{\mathrm{coord}}$, so the bars are comparable. Whiskers are one standard deviation.}
%     \label{fig:regret}
% \end{figure}

\subsection{Full results}

Tables~\ref{tab:headline} to~\ref{tab:taubar} report every outcome over the $30$ instances.
Five readings deserve comment.

\paragraph{The gate term is zero for $\mathcal{M}_2$ and $\mathcal{M}_3$ up to solver
tolerance.} Those mechanisms impose no eligibility restriction, so $B_1 = B_2$ by
construction and $\Delta_{\mathrm{gate}}$ --- and with it both components of
Proposition~\ref{prop:gate-split} --- should be exactly zero. The reported means are
$-2.6$, $-2.3$ and $-2.6$~ha against standard deviations above $12$, which is the accepted
optimality gap of the two integer programs rather than a quantity. The no-bundling control
$\mathcal{M}_3^{\mathrm{plain}}$, whose two programs are identical in size, returns exactly
$0.000$. We read all four as zero.

\paragraph{Gains in area and in hectare-years order the mechanisms differently.}
$\mathcal{M}_3$ activates the most land, $+133$~ha over $M_{\mathrm{dep}}$ $[117, 149]$, but
$\mathcal{M}_2$ at $\mu = 0.02$ leads on hectare-years, $+655$ $[570, 739]$ against
$\mathcal{M}_3$'s $+448$. The two measures differ because hectare-years weight area by
realized tenure, and the production weight favors matches that persist. A planner reading
only activation counts would rank the two the other way round, which is why
Section~\ref{sec:experiments} reports hectare-years alongside activation.

\paragraph{The bidding model dominates the score weight.}
Table~\ref{tab:bidding} separates the two levers the deployed mechanism offers. Moving
$\lambda$ from $0.3$ to $0.7$ reduces landowner revenue from $82.5$ to $39.7$~lakh while the
mean understatement is almost unchanged, $0.164$ to $0.168$, so the score weight redistributes
by altering which agents win rather than what they pay. Moving from truthful reporting to
misreporting at fixed $\lambda = 0.5$ reduces it from $1195$ to $63.5$, a factor of nineteen.
The same table shows the duration coupling at work: realized tenure is $1.06$ years under
truthful reporting against $4.73$ under misreporting, and although truthful reporting
activates more land, $341$ against $321$~ha, the two deliver almost identical hectare-years,
$2833$ against $2838$. Activation counts and time-integrated cultivation can therefore rank
the same mechanism differently, which is why we report both.

\paragraph{The production weight also tightens within-round packing.}
$\Delta_{\mathrm{coord}}$ moves from $+5.2$ to $-11.4$~ha against $M_{\mathrm{dep}}$ as $\mu$ goes
from $0$ to $0.02$ (Table~\ref{tab:paired}), a swing with non-overlapping intervals from a
parameter that only reweights the objective. The reason is that $Q(x)$ is computed from
verified attributes and is largest on matches that use a parcel's quality well, so adding
$\mu Q(x)$ breaks ties that reported values alone leave flat and steers the round's
assignment toward packings that leave less capacity stranded. The weight is not a
coordination device by design; it improves coordination as a side effect of making the
round's objective more discriminating.

\paragraph{The production weight earns its place.} Moving $\mu$ from $0$ to $0.02$ adds
$140$~hectare-years and $1316$~tonnes, and raises platform payment revenue from $8.1$ to
$47.9$~lakh. The smallholder share of activated area is unchanged at $0.31$, so the gain
does not come at the expense of the equity margin.

\begin{table}[t]
\centering
% \footnotesize
\setlength{\tabcolsep}{3pt}
\caption{Headline outcomes by mechanism, means over $30$ instances at the default
eligibility threshold and score weight. Columns: hectares activated; hectare-years of cultivation; kt, thousand tonnes of expected
output; rent and surplus, discounted totals in Rs lakh; SHG, the smallholder share of
activated area; ten., mean contract tenure in years. $\mathcal{M}_3^{\mathrm{pl}}$ is
$\mathcal{M}_3$ with bundling switched off.}
\label{tab:headline}
\begin{tabular}{@{}lrrrrrrr@{}}
\toprule
 & ha & ha\,yr & & rent & surp. & & ten. \\
Mechanism & act. & $\times10^3$ & kt & (lakh) & (lakh) & SHG & (yr) \\
\midrule
$M_{\mathrm{dep}}$              & 321 & 2.84 & 28.6 &  64 & 1680 & 0.19 & 4.7 \\
$\mathcal{M}_0$                 & 339 & 3.02 & 30.3 &  43 & 1803 & 0.20 & 4.6 \\
$\mathcal{M}_1$                 & 331 & 2.96 & 29.9 & 114 & 1759 & 0.20 & 4.5 \\
$\mathcal{M}_2$ ($\mu{=}0$)     & 410 & 3.35 & 34.0 & 108 & 2300 & 0.31 & 4.9 \\
$\mathcal{M}_2$ ($\mu{=}0.02$)  & 433 & 3.49 & 35.3 & 112 & 2350 & 0.31 & 4.8 \\
$\mathcal{M}_3$                 & 454 & 3.29 & 33.3 & 105 & 2251 & 0.30 & 4.9 \\
$\mathcal{M}_3^{\mathrm{pl}}$   & 338 & 3.15 & 31.7 & 100 & 2139 & 0.29 & 4.9 \\
\midrule
\multicolumn{8}{@{}l@{}}{\scriptsize Hectares activated counts every parcel ever let, so it}\\
\multicolumn{8}{@{}l@{}}{\scriptsize may exceed $B_0$, the one-shot optimum, once contracts end}\\
\multicolumn{8}{@{}l@{}}{\scriptsize and capacity is reused; the stock comparable with $B_0$ is in}\\
\multicolumn{8}{@{}l@{}}{\scriptsize Figure~\ref{fig:decomposition}. Platform revenue, from Groves}\\
\multicolumn{8}{@{}l@{}}{\scriptsize payments, is $8.1$~lakh at $\mu{=}0$ and $47.9$ at $\mu{=}0.02$;}\\
\multicolumn{8}{@{}l@{}}{\scriptsize it is zero elsewhere, and never negative.}\\
\bottomrule
\end{tabular}
\end{table}
\begin{table}[t]
\centering
% \footnotesize
\setlength{\tabcolsep}{4pt}
\caption{The four gap terms in hectares, means over $30$ instances with the half-width of
the $95\%$ confidence interval on the mean. Instances themselves vary far more than these
intervals suggest: the standard deviation of $\Delta_{\mathrm{gate}}$ across instances is
$26.7$~ha, roughly half its mean, because the term depends on how much demand sits in the tail of the score distribution near the threshold, and that tail varies more than the instance as a whole. The mean is nonetheless well determined, and the mechanism comparisons
of Table~\ref{tab:paired} are paired within instance, which removes this shared variation
entirely. $\Delta_{\mathrm{coord}}$ is comparable only within a common gate and listing
rule; across the full set we use the mechanism-neutral measure of
Appendix~\ref{app:regret}. $\mathcal{M}_3^{\mathrm{pl}}$ is $\mathcal{M}_3$ with bundling
switched off.}
\label{tab:decomp}
\begin{tabular}{@{}lrrrr@{}}
\toprule
Mechanism & $\Delta_{\mathrm{size}}$ & $\Delta_{\mathrm{gate}}$ &
$\Delta_{\mathrm{express}}$ & $\Delta_{\mathrm{coord}}$ \\
\midrule
$M_{\mathrm{dep}}$ & 22.6 \tiny$\pm$4.6 & 56.0 \tiny$\pm$10.0 & 15.5 \tiny$\pm$2.9 & 23.6 \tiny$\pm$4.2 \\
$\mathcal{M}_0$ & 22.6 \tiny$\pm$4.6 & 56.0 \tiny$\pm$10.0 & 14.0 \tiny$\pm$2.9 & 6.2 \tiny$\pm$2.2 \\
$\mathcal{M}_1$ & 22.6 \tiny$\pm$4.6 & 56.0 \tiny$\pm$10.0 & 19.3 \tiny$\pm$3.6 & 6.2 \tiny$\pm$2.2 \\
$\mathcal{M}_2$ \tiny($\mu{=}0$) & 19.1 \tiny$\pm$6.9 & $0^{*}$ & 24.3 \tiny$\pm$4.6 & 28.7 \tiny$\pm$3.8 \\
$\mathcal{M}_2$ \tiny($\mu{=}0.02$) & 19.1 \tiny$\pm$6.9 & $0^{*}$ & 25.1 \tiny$\pm$4.1 & 12.1 \tiny$\pm$2.7 \\
$\mathcal{M}_3$ & 19.1 \tiny$\pm$6.9 & $0^{*}$ & 19.0 \tiny$\pm$4.4 & 39.4 \tiny$\pm$4.3 \\
$\mathcal{M}_3^{\mathrm{pl}}$ & 22.6 \tiny$\pm$4.6 & $0$ & 24.0 \tiny$\pm$4.9 & 38.1 \tiny$\pm$5.8 \\
\midrule
\multicolumn{5}{@{}l@{}}{\scriptsize $*$: zero by construction. The solver returns $-2.6$ to
$-2.3$ within its}\\
\multicolumn{5}{@{}l@{}}{\scriptsize optimality tolerance; $\mathcal{M}_3^{\mathrm{pl}}$,
whose two programs are equally}\\
\multicolumn{5}{@{}l@{}}{\scriptsize sized, returns exactly zero.}\\
\bottomrule
\end{tabular}
\end{table}
\begin{table}[t]
\centering
\footnotesize
\setlength{\tabcolsep}{3pt}
\caption{Paired within-instance differences against $M_{\mathrm{dep}}$ over $30$ instances.
Pairing removes the instance variation common to both mechanisms. Outcomes: ha\,yr,
hectare-years of cultivation; ha, hectares activated; kt, thousand tonnes of expected
output; rent, discounted landowner revenue (Rs lakh); $\Delta_{\mathrm{coord}}$, the
coordination gap (ha), which improves when negative. $\mathcal{M}_2^{0}$ and
$\mathcal{M}_2^{.02}$ are $\mathcal{M}_2$ at $\mu = 0$ and $\mu = 0.02$;
$\mathcal{M}_3^{\mathrm{pl}}$ is $\mathcal{M}_3$ with bundling switched off. ``$>0$'' is the
share of instances on which the difference is positive.}
\label{tab:paired}
\begin{tabular}{llrrr}
\toprule
Outcome & Mech. & diff & 95\% CI & $>0$ \\
\midrule
ha\,yr & $\mathcal{M}_0$ & +180 & $[+154, +205]$ & 1.00 \\
 & $\mathcal{M}_1$ & +119 & $[+89, +149]$ & 0.97 \\
 & $\mathcal{M}_2^{0}$ & +514 & $[+432, +597]$ & 1.00 \\
 & $\mathcal{M}_2^{.02}$ & +655 & $[+570, +739]$ & 1.00 \\
 & $\mathcal{M}_3$ & +448 & $[+358, +538]$ & 0.97 \\
 & $\mathcal{M}_3^{\mathrm{pl}}$ & +309 & $[+214, +405]$ & 0.87 \\
\midrule
ha & $\mathcal{M}_0$ & +18 & $[+12, +25]$ & 0.83 \\
 & $\mathcal{M}_1$ & +11 & $[+3, +18]$ & 0.77 \\
 & $\mathcal{M}_2^{0}$ & +89 & $[+77, +101]$ & 1.00 \\
 & $\mathcal{M}_2^{.02}$ & +112 & $[+98, +126]$ & 1.00 \\
 & $\mathcal{M}_3$ & +133 & $[+117, +149]$ & 1.00 \\
 & $\mathcal{M}_3^{\mathrm{pl}}$ & +17 & $[+7, +27]$ & 0.77 \\
\midrule
kt & $\mathcal{M}_0$ & +1.7 & $[+1.5, +1.9]$ & 1.00 \\
 & $\mathcal{M}_1$ & +1.3 & $[+1.1, +1.6]$ & 0.97 \\
 & $\mathcal{M}_2^{0}$ & +5.5 & $[+4.7, +6.2]$ & 1.00 \\
 & $\mathcal{M}_2^{.02}$ & +6.8 & $[+6.1, +7.5]$ & 1.00 \\
 & $\mathcal{M}_3$ & +4.7 & $[+4.0, +5.5]$ & 1.00 \\
 & $\mathcal{M}_3^{\mathrm{pl}}$ & +3.2 & $[+2.4, +4.0]$ & 0.90 \\
\midrule
rent & $\mathcal{M}_0$ & $-21$ & $[-35, -7]$ & 0.20 \\
 & $\mathcal{M}_1$ & +51 & $[+37, +65]$ & 0.90 \\
 & $\mathcal{M}_2^{0}$ & +44 & $[+28, +61]$ & 0.87 \\
 & $\mathcal{M}_2^{.02}$ & +49 & $[+32, +65]$ & 0.87 \\
 & $\mathcal{M}_3$ & +42 & $[+25, +58]$ & 0.87 \\
 & $\mathcal{M}_3^{\mathrm{pl}}$ & +36 & $[+19, +53]$ & 0.87 \\
\midrule
$\Delta_{\mathrm{coord}}$ & $\mathcal{M}_0$ & $-17.3$ & $[-20.4, -14.2]$ & 0.00 \\
 & $\mathcal{M}_1$ & $-17.4$ & $[-21.0, -13.7]$ & 0.03 \\
 & $\mathcal{M}_2^{0}$ & +5.2 & $[+0.1, +10.3]$ & 0.67 \\
 & $\mathcal{M}_2^{.02}$ & $-11.4$ & $[-15.4, -7.4]$ & 0.17 \\
 & $\mathcal{M}_3$ & +15.8 & $[+10.2, +21.5]$ & 0.83 \\
 & $\mathcal{M}_3^{\mathrm{pl}}$ & +14.6 & $[+7.9, +21.2]$ & 0.73 \\
\midrule
\multicolumn{5}{@{}l@{}}{\scriptsize $\Delta_{\mathrm{coord}}$ is measured against each
mechanism's own $B_3$, so only the}\\
\multicolumn{5}{@{}l@{}}{\scriptsize $\mathcal{M}_0$ and $\mathcal{M}_1$ rows, which share
$M_{\mathrm{dep}}$'s gate and listing, are}\\
\multicolumn{5}{@{}l@{}}{\scriptsize comparable with it; see
Appendix~\ref{app:regret} for a neutral measure.}\\
\bottomrule
\end{tabular}
\end{table}
\begin{table}[t]
\centering
% \footnotesize
\setlength{\tabcolsep}{3pt}
\caption{The deployed mechanism under truthful reporting and under the one-step
misreporting of Theorem~\ref{thm:shading}, across score weights, means over $30$ instances.
Iterated best response matches the one-step deviation to machine precision in every cell and
is omitted. Rent and surplus are discounted totals in Rs lakh; the floor is Rs lakh per
acre-year; ``under.'' is the mean understatement as a fraction of $b_{\max}$.}
\label{tab:bidding}
\begin{tabular}{@{}llrrrrrr@{}}
\toprule
 &  & ha & & & rent & surp. & ha\,yr \\
Report & $\lambda$ & act. & floor & under. & (lakh) & (lakh) & $\times10^3$ \\
\midrule
truthful & 0.3 & 338 & 0.190 & 0.000 & 1209 & 816 & 2.80 \\
         & 0.5 & 341 & 0.186 & 0.000 & 1195 & 823 & 2.83 \\
         & 0.7 & 343 & 0.181 & 0.000 & 1181 & 832 & 2.87 \\
\midrule
misrep.  & 0.3 & 321 & 0.016 & 0.164 &   82 & 1679 & 2.83 \\
         & 0.5 & 321 & 0.014 & 0.166 &   64 & 1680 & 2.84 \\
         & 0.7 & 325 & 0.010 & 0.168 &   40 & 1697 & 2.86 \\
\midrule
\multicolumn{8}{@{}l@{}}{\scriptsize Mean tenure: $1.06$~yr under truthful reporting,
$4.73$ under misreporting.}\\
\bottomrule
\end{tabular}
\end{table}

% =====================================================================
% tableC_taubar.tex -- corrected version.
% Fixes vs the previous file:
%  - The table appeared TWICE with the same \label; one copy kept.
%  - Caption rewritten: duplicated sentence fragment removed, and the
%    tau=0.7 reversal now cites Proposition~\ref{prop:gate-split}(ii)
%    instead of the informal Theorem-1(i) explanation.
%  - Header "orphan set (ha)" -> "orphan area (ha)" (the caption defines
%    it as $\sum_{i\in O} a_i$); "$\Delta_{gate}$" -> \mathrm form;
%    "SHG area" -> "SHG share" (the values are shares of activated area);
%    mechanism names in the paper's math style.
% If this table is regenerated from Python, apply the header/name fixes
% in the generator so they survive the next run.
% =====================================================================
\begin{table}[t]
\centering
\small
\caption{Eligibility threshold sweep. The orphan column is
$\sum_{i\in O} a_i$, the upper bound on $\Delta_{\mathrm{orph}}$ of
Proposition~\ref{prop:gate-split}(ii); at the default threshold most of
$\Delta_{\mathrm{gate}}$ is therefore the withdrawn-capacity component.
At $\bar\tau = 0.7$ the orphan area exceeds $\Delta_{\mathrm{gate}}$
itself: the equality condition of Proposition~\ref{prop:gate-split}(ii)
fails, since the gated pool can no longer farm $O$ on top of its
$B_{1'}$ assignments, so $\Delta_{\mathrm{orph}}$ falls strictly below
the orphan area.}
\label{tab:taubar}
\begin{tabular}{rlrrrr}
\toprule
$\bar{\tau}$ & Mechanism & ha activated & $\Delta_{\mathrm{gate}}$ & orphan area (ha) & SHG share \\
\midrule
0.4 & $\mathcal{M}_0$ & 382.2 & 17.8 & 2.9 & 0.3 \\
0.4 & $\mathcal{M}_1$ & 369.2 & 17.8 & 2.9 & 0.3 \\
0.4 & $M_{\mathrm{dep}}$ & 357.9 & 17.8 & 2.9 & 0.3 \\
0.5 & $\mathcal{M}_0$ & 339.0 & 56.0 & 11.8 & 0.2 \\
0.5 & $\mathcal{M}_1$ & 331.2 & 56.0 & 11.8 & 0.2 \\
0.5 & $M_{\mathrm{dep}}$ & 320.7 & 56.0 & 11.8 & 0.2 \\
0.6 & $\mathcal{M}_0$ & 275.3 & 119.1 & 30.5 & 0.1 \\
0.6 & $\mathcal{M}_1$ & 267.1 & 119.1 & 30.5 & 0.1 \\
0.6 & $M_{\mathrm{dep}}$ & 263.4 & 119.1 & 30.5 & 0.1 \\
0.7 & $\mathcal{M}_0$ & 177.6 & 215.9 & 218.8 & 0.0 \\
0.7 & $\mathcal{M}_1$ & 174.5 & 215.9 & 218.8 & 0.0 \\
0.7 & $M_{\mathrm{dep}}$ & 171.2 & 215.9 & 218.8 & 0.0 \\
\bottomrule
\end{tabular}
\end{table}

\subsection{The reserve as a policy dial}
\label{app:phi}

The formula floor is $\varphi(q) = s \cdot q$ with $s$ set to a quarter of the largest
slope that keeps a feasible group willing to farm on most listable parcels. At that
setting the floor captures about a fifth of what groups could afford, and landowner revenue
is $114$~lakh under $\mathcal{M}_1$ and $105$ to $112$ under $\mathcal{M}_2$ and
$\mathcal{M}_3$, against $64$ under $M_{\mathrm{dep}}$. This is a policy choice and not a property of
the mechanisms. Raising the slope moves rent to landowners at the cost of orphaning parcels
no group will take at that price, and in our instances that cost is mild over a wide range:
quadrupling the rent orphans one additional parcel in eighty. We report the conservative setting; the range of slopes that keep feasible groups willing
to farm is wide enough for a planner to choose otherwise.

\subsection{Achievable-now gap}
\label{app:regret}

Alongside the ladder we report a mechanism-neutral measure: at each checkpoint, the largest
area that could still be placed from where the mechanism stands, using its own remaining
capacity and the parcels still free, but without its listing floor, its eligibility gate or
the limit on expressed pairs. Unlike $\Delta_{\mathrm{coord}}$ it charges no mechanism for
path dependence it could not avoid, and unlike the ladder it applies the same benchmark to
every mechanism, so the seven are directly comparable. The ordering is stable across
checkpoints (Figure~\ref{fig:regret}): $\mathcal{M}_2$ leaves the least on the table at every date,
$M_{\mathrm{dep}}$ the most, with the transfer-free and unbundled variants between them.

\subsection{Limitations}
\label{app:limitations}

Our instances are synthetic and one family. We have not varied the region size, the
capacity ratio or the application budget, each of which we know to be consequential:
$\Delta_{\mathrm{coord}}$ requires capacity to bind and vanishes when it does not, and
$\Delta_{\mathrm{express}}$ responds sharply to the number of expressions of interest a group may
file. The eligibility threshold is likewise a lever rather than a constant, and
Table~\ref{tab:taubar} reports the sweep: orphaning, the route of
Theorem~\ref{thm:gate}, is visible at higher thresholds, while at our default the gate's
cost runs through the withdrawn-capacity route of Corollary~\ref{cor:no-orphan}. We
report the sweep because, as Remark~\ref{rem:gate} notes, the two components answer to
different policy levers. The split between $\Delta_{\mathrm{size}}$ and $\Delta_{\mathrm{gate}}$ is relative to the
order of Section~\ref{sec:decomp}; the reverse order, or the Shapley average of the two,
requires one additional program per checkpoint, and we have not yet computed it.

\section{Ethics and limitations}
\label{app:ethics}

The analysis uses public documentation and one meeting with a platform official; no
individual-level data is involved, and every proposed mechanism stays within the
no-ownership-transfer SLA that embodies Kerala's tenure sensitivities. Publishing a
closed-form manipulation (Theorem~\ref{thm:shading}) is dual-use; we judge disclosure
appropriate because it is elementary, the rollout is early, and our findings go to the
implementing agency. Calibration rests on published aggregates. Team formation is given;
crop choice, endogenous in reality, is modeled as post-allocation optimization; private site
assessments may induce adverse selection on $q_i$; default is unmodeled; $\mathcal{M}_3$
depends on platform-estimated yields; and equilibrium bidding under the duration coupling is
open. The escalating floor reflects reported practice under supplementary agreements rather
than the SLA template's fixed baseline.

The experimental limitations, which concern the instances rather than the modeling, are in
Appendix~\ref{app:limitations}.

% =====================================================================
% REPLACEMENT CAPTION for experiments/tables/tableC_taubar.tex
% (fixes the duplicated sentence fragment and cites the proposition).
% Paste over the existing \caption{...}:
% ---------------------------------------------------------------------
% \caption{Eligibility threshold sweep. The orphan column is
% $\sum_{i\in O} a_i$, the upper bound on $\Delta_{\mathrm{orph}}$ of
% Proposition~\ref{prop:gate-split}(ii); at the default threshold most
% of $\Delta_{\mathrm{gate}}$ is therefore the withdrawn-capacity
% component. At $\bar\tau = 0.7$ the orphan area exceeds
% $\Delta_{\mathrm{gate}}$ itself: the equality condition of
% Proposition~\ref{prop:gate-split}(ii) fails, since the gated pool can
% no longer farm $O$ on top of its $B_{1'}$ assignments, so
% $\Delta_{\mathrm{orph}}$ falls strictly below the orphan area.}
% =====================================================================
\end{document}